\documentclass[10pt,journal]{IEEEtran}

\ifCLASSOPTIONcompsoc
  \usepackage[nocompress]{cite}
\else
  \usepackage{cite}
\fi

\usepackage{graphicx}
\usepackage{amsmath,amssymb,amsthm}
\usepackage{array}
\usepackage{booktabs}
\usepackage{tabularx}
\usepackage{multirow}
\usepackage{algorithm}
\usepackage{algpseudocode}

\newtheorem{proposition}{Proposition}
\newtheorem{definition}{Definition}

\ifCLASSOPTIONcompsoc
  \usepackage[caption=false,font=footnotesize,labelfont=sf,textfont=sf]{subfig}
\else
  \usepackage[caption=false,font=footnotesize]{subfig}
\fi

\usepackage{url}
\usepackage{balance}
\usepackage{xcolor}
\graphicspath{{figures/}}
\usepackage[
    colorlinks=true,
    linkcolor=black,
    citecolor=black,
    urlcolor=black,
    bookmarks=true,
    bookmarksnumbered=true,
    unicode=true,
    pdftitle={VulDelta: Difference-Centric Pairwise Vulnerability Detection via Joint Role Attribution},
    pdfsubject={Paired vulnerability detection},
    pdfkeywords={paired vulnerability detection, joint role attribution, difference-centric representation, large language models, knowledge graph}
]{hyperref}
\usepackage{orcidlink}

\makeatletter
\let\@afterindentfalse\@afterindenttrue
\@afterindenttrue
\makeatother
\begin{document}

\title{VulDelta: Difference-Centric Pairwise Vulnerability Detection via Joint Role Attribution}

\author{Wenjing~Cai,~Jiayu~Meng,~Weisong~Sun,~Peizhuo~Lv,~Jiawei~He,~Xiaoyuan~Xie,~and~Lipeng~Gao
\thanks{This work was supported in part by the Basic Research Programs of Taicang in 2024 under Grant TC2024JC41, in part by the Key Research and Development Program of Shaanxi Province in 2025—Key Project under Grant 2025CY-GJHX-06, and in part by the Key Research and Development Program of Shaanxi Province in 2026 under Grant 2026PT-KXJ-068.(\textit{Corresponding author: Lipeng Gao})

Wenjing Cai is with the School of Software, Northwestern Polytechnical University, Xi'an 710072, China (e-mail: caiwenjing@nwpu.edu.cn).

Jiayu Meng is with the School of Cybersecurity, Northwestern Polytechnical University, Xi'an 710072, China (e-mail: mengjiayu@mail.nwpu.edu.cn).

Weisong Sun, Peizhuo Lv are with the College of Computing and Data Science, Nanyang Technological University, Singapore 639798 (e-mail: weisong.sun@ntu.edu.sg; lvpeizhuo@gmail.com).

Jiawei He is with the State Key Laboratory for Novel Software Technology, Nanjing University, Nanjing 210093, China (e-mail: jiaweihe0115@163.com).

Xiaoyuan Xie is with the School of Computer Science, Wuhan University, Wuhan 430072, China (e-mail: xxie@whu.edu.cn).

Lipeng Gao is with the School of Software, Northwestern Polytechnical University, Xi'an 710072, China, and also with the Yangtze River Delta Research Institute of NPU, Taicang, Taicang 215400, China (e-mail: gaolipeng@nwpu.edu.cn).

}
}

\markboth{IEEE Transactions on Software Engineering,~Vol.~XX, No.~X, XXXX~2026}%
{Cai \MakeLowercase{\textit{et al.}}: VulDelta: Difference-Centric Pairwise Vulnerability Detection via Joint Role Attribution}

\maketitle

\begin{abstract}
Paired vulnerability detection asks which of two highly similar code snippets
is vulnerable and which is patched. Existing detectors fail for three reasons:
independent scoring causes label collapse on near-identical code, identical
code bulk dilutes the few decisive lines, and knowledge retrieval often serves
as a label shortcut rather than directional evidence.

We present \textbf{VulDelta}, a difference-centric framework that formulates
paired detection as joint role attribution. VulDelta resolves these issues via
one decision structure and two supporting representations: a symmetric
four-way hypothesis space for joint role attribution, a difference-centric
profile (diff, bilateral behaviors, and shared context), and a two-layer
knowledge graph for symmetric evidence retrieval.

On the PrimeVul benchmark, VulDelta achieves \textbf{84.60\% pair accuracy}:
$+$12.9 pp over a single joint-prompt baseline (C1: 71.72\%) and $+$64.4 pp
over retrieval- and debate-based paired detectors (Vul-RAG and VulTrial:
20.23\% each), at 6.7$\times$ token cost. Ablations confirm joint attribution
as the dominant, statistically significant gain. Error analysis reveals that
97.0\% of remaining errors are direction reversals, pinpointing directional
security semantics as the next frontier.
\end{abstract}

\begin{IEEEkeywords}
paired vulnerability detection, joint role attribution, difference-centric
representation, large language models, vulnerability knowledge graph,
retrieval-augmented generation
\end{IEEEkeywords}

\section{Introduction}
\label{sec:intro}

\IEEEPARstart{T}{he} National Vulnerability Database now exceeds 270,000
CVEs~\cite{nist2026nvd}. Every security patch and backport forces analysts to
decide whether a change removes a weakness or merely reshapes code, shifting
evaluation from function-level classification to \textbf{paired detection}:
given two highly similar snippets, which is vulnerable and which is patched?
Fig.~\ref{fig:motivation}(a) shows the difficulty: the two functions differ by
one line---the patched side (Y) inserts
\texttt{if (ptr == NULL) return -1;} before dereferencing \texttt{ptr}, while
the vulnerable side (X) lacks this guard. The diff is superficially trivial,
yet assigning its direction requires recognizing that the missing guard
violates a safety condition on every path to the dereference
(Fig.~\ref{fig:motivation}(b)).

Paired detection is difficult for three reasons. \textbf{First, direction is
relational.} Vulnerable and patched are roles in a relation, not attributes of
a single snippet: each side may look risky in isolation, and only comparison
reveals which side establishes the safety condition
(Fig.~\ref{fig:motivation}(b)). \textbf{Second, decisive evidence is sparse and
easily mimicked.} The security-critical signal concentrates in the changed
lines amid identical code, and form-similar guards do not always establish
safety---one may reverse polarity, check the wrong pointer, or miss a later
dereference (Fig.~\ref{fig:motivation}(c))~\cite{ullah2024llms}. \textbf{Third, retrieval must be symmetric.} Evidence must be evaluated under each direction hypothesis;per-snippet retrieval turns a guard pattern into a label shortcut rather than directional evidence.

Existing methods do not address these difficulties. Although shift to commit-level or patch-level detection has been explored~\cite{li2023commit, vulpatch2024}, deep-learning detectors and recent LLMs \textbf{score snippets independently}~\cite{fu2022linevul,guo2022unixcoder,du2026vulrag}, which collapses on near-identical pairs;
knowledge-enhanced methods (e.g., Vul-RAG~\cite{du2026vulrag}) retrieve
evidence per snippet, and debate-based methods argue per snippet, so both treat
historical cases as label shortcuts rather than directional evidence.
Independent scoring ignores the relational direction, whole-function inputs
dilute the changed lines, and asymmetric retrieval cannot test directional
hypotheses.

We present \textbf{VulDelta}, a difference-centric framework that casts paired
detection as joint role attribution, built from \textbf{one decision structure
and two supporting representations}: (i) a symmetric four-way hypothesis space
that makes direction part of the output rather than an inference from two
independent labels; (ii) a difference-centric profile---line-level diff,
bilateral behaviors, and shared context---that models the change operation and
its risk condition, separating valid patches from deceptive form-similar
guards; and (iii) a two-layer knowledge graph whose templates and instances are
retrieved symmetrically under each hypothesis, grounding the verdict on
traceable evidence.

On PrimeVul, VulDelta reaches \textbf{84.60\% pair accuracy}: $+$64.4 pp over
the strongest retrieval- and debate-based paired detectors (Vul-RAG and
VulTrial: 20.23\% each) and $+$12.9 pp over a joint-prompt baseline that sees
the pair together but lacks difference representations and evidence (C1:
71.72\%), at 6.7$\times$ the token cost of C1 (9,347 vs.\ 1,391 tokens per
pair). Ablations confirm joint attribution as the dominant, statistically
significant gain; 97.0\% of remaining errors are direction reversals,
pinpointing directional security semantics as the next bottleneck.

Our contributions are:
\begin{itemize}
    \item \textbf{Joint role attribution.} A four-way decision space that makes
    direction part of the output, not an inference from two independently
    assigned labels; on PrimeVul this structure supplies the dominant,
    statistically significant gain over independent scoring.
    \item \textbf{Difference-centric representation.} A location--operation--condition
    profile (diff, bilateral behaviors, shared context) that isolates
    security-critical changes and distinguishes valid patches from deceptive
    form-similar guards.
    \item \textbf{Evidence-enhanced evaluation.} A two-layer graph with
    symmetric four-hypothesis retrieval providing traceable evidence; we
    release all codes, prompts, and artifacts.
\end{itemize}

Section~\ref{sec:motivation} provides background and motivation,
Section~\ref{sec:related} reviews related work, Section~\ref{sec:method}
details VulDelta, and Sections~\ref{sec:experiments}--\ref{sec:discussion}
report experiments and discussion.
\section{Background and Motivation}
\label{sec:motivation}

\subsection{Paired Detection as a Relational Task}
\label{sec:security_relations}

\begin{definition}[Paired vulnerability detection]
\label{def:paired}
Given two functions $X$ and $Y$ with unknown labels $y_X,y_Y\in\{0,1\}$
($1$ denotes vulnerable), a paired detector returns
$(\hat y_X,\hat y_Y)\in\{0,1\}^2$. The pair is correct iff $\hat y_X=y_X$ and
$\hat y_Y=y_Y$ simultaneously.
\end{definition}

Fig.~\ref{fig:motivation}(a) shows a CWE-476 example from
PrimeVul~\cite{ding2025vulnerability}: the vulnerable version executes
\texttt{ptr->field = x}, while the patched version inserts
\texttt{if (ptr == NULL) return -1;} before the same dereference. The four
possible outputs are the role hypotheses $\mathcal H=\{\mathrm{H1}{=}(1,0),
\mathrm{H2}{=}(0,0),\mathrm{H3}{=}(0,1),\mathrm{H4}{=}(1,1)\}$, where H1 and
H3 encode opposite patch directions and H2/H4 retain same-label outcomes.
Independent analysis can flag a risky dereference on both sides without
assigning direction; the correct conclusion is relational: \texttt{ptr} must
be non-null on every path reaching the dereference, so the side lacking this
condition is vulnerable and the side establishing it is patched.

\subsection{Why Independent Decisions Collapse}
\label{sec:collapse}

The failure of independent scoring is structural, not a matter of model
capacity. Vulnerable and patched versions of the same function are
near-duplicates differing in a small region, so a detector whose decision
depends on overall semantics produces highly correlated scores for the two
sides.

\begin{proposition}[Score collapse]
\label{prop:collapse}
If a single-snippet detector assigns the same label to both sides of a
vulnerable--patched pair, the pair is incorrect. Consequently, pair accuracy
is at most the fraction of pairs on which the detector assigns different
labels to the two sides.
\end{proposition}

A complete proof is provided in the Supplementary Material. This explains why
function-level accuracy is a poor proxy for paired performance: the more a
representation emphasizes shared function semantics, the closer the two sides'
scores become, and pair accuracy collapses toward zero. Empirically, four
fine-tuned detectors reach function accuracy between 0.091 and 0.521 but pair
accuracy below 1.61\%, and mainstream LLMs reach only 0.06--0.14 pair
accuracy~\cite{ding2025vulnerability,du2026vulrag}. A joint decision removes
the collapse by construction: instead of asking ``is this function
vulnerable?'' twice, it asks ``which role assignment explains the difference
between these two functions?'', so the model cannot return two identical
labels by default.

\subsection{Why Whole-Function Inputs Dilute}
\label{sec:dilution}

Joint input alone is insufficient: the discriminative signal is a small change
and its safety conditions, whereas the rest of the function contributes
identical tokens on both sides---concatenation doubles the input but leaves
the decision-relevant region roughly constant.

\begin{figure*}[!t]
\centering
\subfloat[Paired detection example]{\includegraphics[width=.33\textwidth]{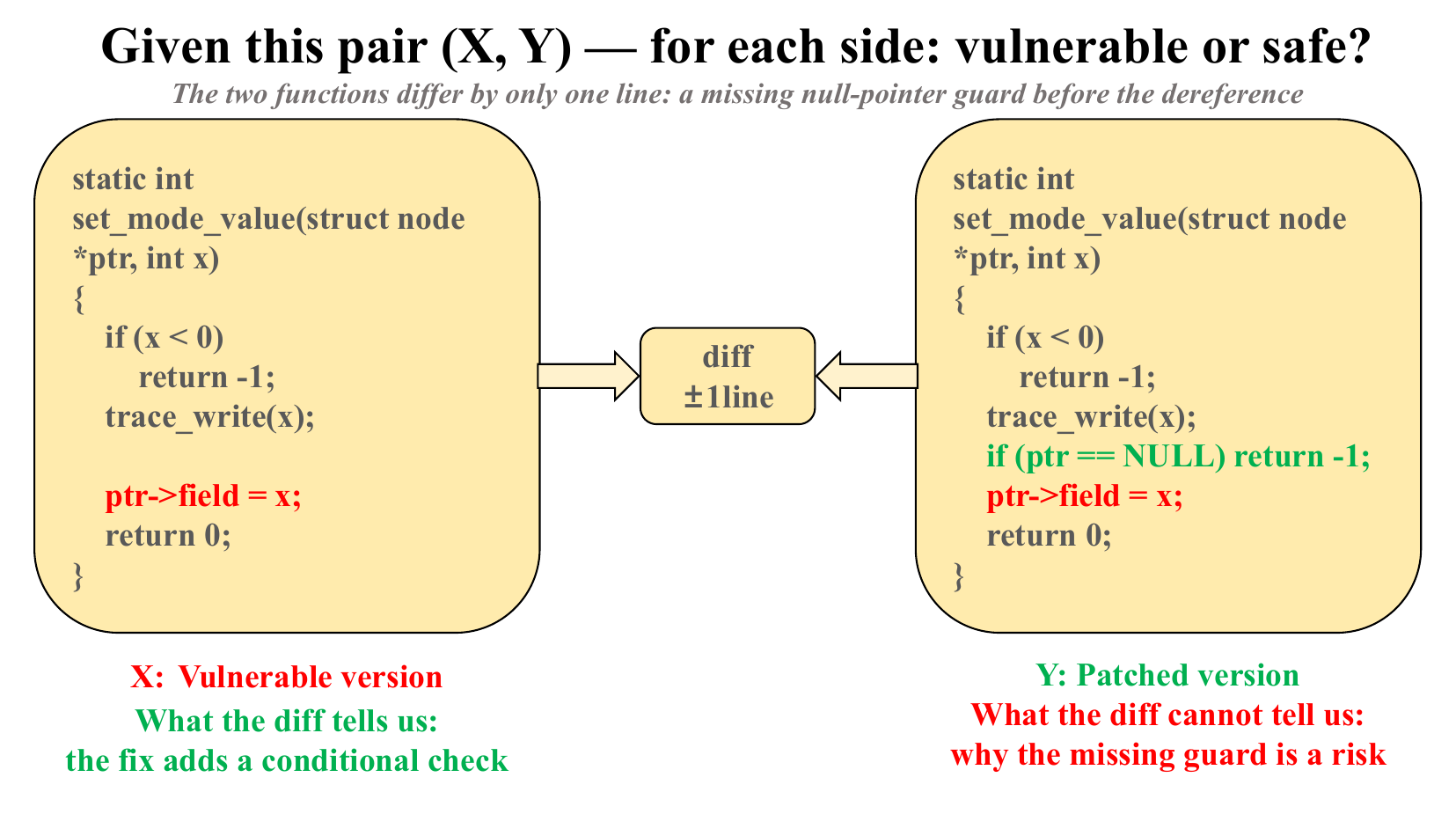}\label{fig:pair_example}}\hfil
\subfloat[Contextual risk conditions]{\includegraphics[width=.33\textwidth]{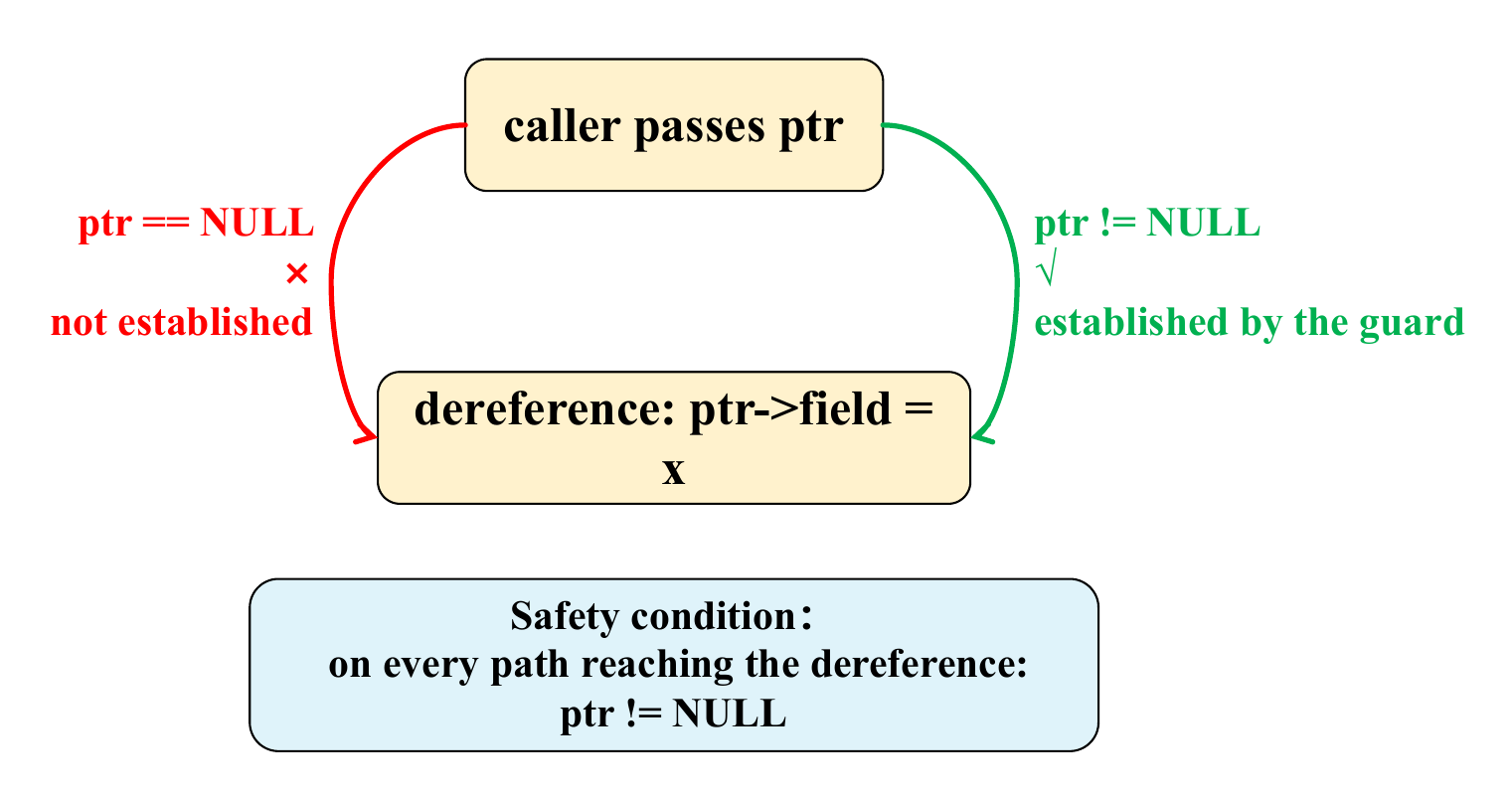}\label{fig:risk_context}}\hfil
\subfloat[Differential security evidence]{\includegraphics[width=.33\textwidth]{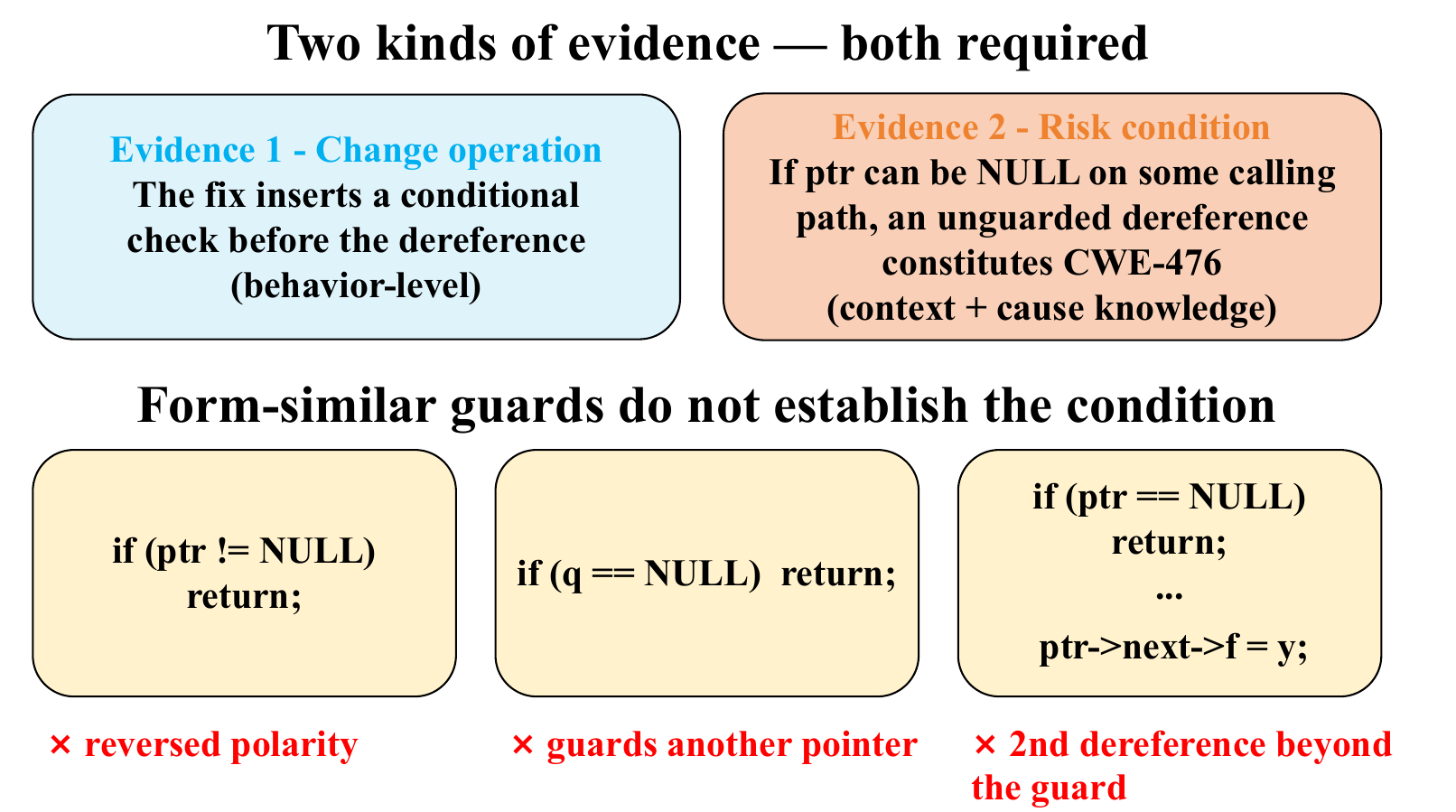}\label{fig:security_evidence}}
\caption{Motivating example: paired detection requires direction, differences, and security conditions.}
\label{fig:motivation}
\end{figure*}

Diff addresses localization but not semantics. A correct decision must answer
three questions (Fig.~\ref{fig:motivation}(a)--(c)): \emph{where} the code
changed (line-level diff identifies the changed regions and their shared
context), \emph{what} operation changed (a bilateral behavior description
states the security-relevant operation on each side), and \emph{why} it
matters (a shared context records whether the guard checks the same object,
covers every path, and survives aliases or later dereferences). A reversed
check, a check of another pointer, or a later unguarded dereference may
resemble a patch textually without satisfying the safety relation, so diff
alone cannot decide direction.

\subsection{Design Requirements}
\label{sec:requirements}

These observations yield three requirements. \textbf{R1: judge the pair
jointly}---input and output must preserve the role relation through one
attribution process rather than post-hoc label composition
(Section~\ref{sec:joint}). \textbf{R2: represent differential security
semantics}---diff anchors security-critical code, while Behavior and Context
describe operations and risk conditions
(Sections~\ref{sec:diff}--\ref{sec:behavior}). \textbf{R3: use historical
knowledge as traceable evidence}---templates and instances should be retrieved
symmetrically and evaluated jointly, not converted directly into labels
(Sections~\ref{sec:graph}--\ref{sec:inference}). R1--R2 are central; R3
enhances them. Table~\ref{tab:requirements} maps each requirement to its
mechanism and validation.

\begin{table}[!t]
\caption{Design requirements, mechanisms, and validations. Ablation stages:
C0 = independent per-snippet; C1 = joint prompt; C2 = C1 + diff;
C3 = C2 + profile; C4 = C3 + retrieval restricted to H1/H3; C5 = full
framework (+H2/H4). Stage-wise $\Delta$ in RQ2 is computed against C5.}
\label{tab:requirements}
\centering\footnotesize
\renewcommand{\arraystretch}{1.12}
\begin{tabularx}{\columnwidth}{@{}p{.07\columnwidth}
>{\raggedright\arraybackslash}p{.28\columnwidth}
>{\raggedright\arraybackslash}X@{}}
\toprule
\textbf{Req.} & \textbf{Mechanism} & \textbf{Validation} \\
\midrule
R1 & Four-hypothesis joint attribution (Section~\ref{sec:joint}) &
RQ1; RQ2 (C0$\rightarrow$C1 and C4$\rightarrow$C5) \\
R2 & Diff anchoring + bilateral Behavior + shared Context
(Sections~\ref{sec:diff}--\ref{sec:behavior}) &
RQ2 (C1$\rightarrow$C2$\rightarrow$C3), RQ4 \\
R3 & Two-layer graph + symmetric retrieval + evidence-constrained
inference (Sections~\ref{sec:graph}--\ref{sec:inference}) &
RQ2 (C3$\rightarrow$C4), RQ3 \\
\bottomrule
\end{tabularx}
\end{table}
\section{Related Work}
\label{sec:related}

Deep-learning detectors map a function or its graph representation to a vulnerability label: CodeBERT \cite{feng2020codebert} learns bimodal code/text representations, LineVul \cite{fu2022linevul} predicts function- and line-level vulnerabilities, UniXcoder \cite{guo2022unixcoder} uses unified cross-modal pretraining, VulDeePecker \cite{li2018vuldeepecker} and Devign \cite{zhou2019devign} established learned program representations, and VulChecker \cite{cheng2023vulchecker} pushes the output to a program point. Recent works further enhance graph-based representations with explicit context and multi-perspective fusion~\cite{grd2024, contextcpg2024}. Open-science studies examine reproducibility and capability boundaries \cite{nong2023open,guo2024outside,chakraborty2022deep}, and Huang et al. \cite{huang2026semantic} show that fine-tuned models may learn functional patterns rather than root causes. All these methods share a single-snippet decision object, so a paired query is answered by two independent calls whose
labels are then composed---exactly where the score collapse of
Proposition~\ref{prop:collapse} arises.

\textbf{Paired and change-centric detection.} PrimeVul \cite{ding2025vulnerability} exposes the limits of function-level evaluation with highly similar vulnerable/patched functions; Vul-RAG \cite{du2026vulrag} improves paired detection via historical knowledge retrieval but still processes snippets independently, and VulTrial \cite{widyasari2026trial} uses mock-court debate. Change-centric analyses establish the change as a unit of analysis: commit-level detection and patch identification systems explicitly model code diffs and AST-level changes~\cite{li2023commit, xu2024spatch, astchange2023, yang2024vfdelta}, while code property graphs \cite{yamaguchi2014modeling} model syntax, control flow, and data flow, and CVEfixes \cite{bhandari2021cvefixes} provides paired vulnerability--fix data at scale. However, a diff says where code changed without saying whether the change makes it safe. VulDelta closes this
gap by keeping the diff as an anchor, adding bilateral behavior and shared
context, and adjudicating the pair rather than the diff alone.

\textbf{LLM-based detection and reasoning.} Chain-of-thought supports vulnerability discovery and repair \cite{nong2024chain} but offers limited paired-task benefits on PrimeVul \cite{ding2025vulnerability}, as recent comprehensive evaluations reveal LLMs still struggle with reliable vulnerability reasoning~\cite{ullah2024llms, understand2025}; program-analysis-filtered context and per-sample explanations improve semantic support \cite{yang2025context,mao2025explainable}; vulnerability-semantic prompting and contrastive CoT attempt to bridge this gap~\cite{vsp2024, contrastivecot2024}; LLM4Vuln \cite{sun2024llm4vuln} decouples reasoning from knowledge and format; IRIS \cite{li2025iris} combines LLMs with static analysis; multi-agent systems such as VulTrial \cite{widyasari2026trial}, Sayagh et al. \cite{sayagh2025think}, VulAgent \cite{wang2025vulagent}, and multi-role consensus mechanisms \cite{mao2024multirow} decompose detection into debating roles whose verdicts are not structurally bound to the argument that mattered. Other work explores historical knowledge, data generation, and fault localization \cite{du2026vulrag,yi2026exploring,wang2025vulagent,yang2024llmao}, and surveys map the space of prompting, fine-tuning, retrieval, and agents \cite{sheng2025llms,kaniewski2026systematic, llmreview2025}. In all these designs the LLM
judges one snippet, with context added to improve that judgment; VulDelta
keeps the LLM as the reasoner but changes what it reasons over---four role
hypotheses, a role-neutral pair profile, and hypothesis-specific evidence---so
the output is a directional relation rather than a label attached to one side.

\textbf{Retrieval-augmented and knowledge-enhanced detection.} Vul-RAG \cite{du2026vulrag} is the closest prior work: it distills semantics, causes, and fixes from historical pairs and checks knowledge items sequentially for a test snippet, suffering from functional-semantic and fixing-solution mismatches. Recent systematic reviews highlight the growing trend of integrating RAG with cybersecurity knowledge~\cite{whenllm2025}, and large code-graph models leverage structured graphs for vulnerability management~\cite{lcm2024}. Knowledge-graph approaches likewise retrieve for one snippet and use the retrieved item as a decision rule or ranking feature. VulDelta instead
retrieves under four role hypotheses, organizes knowledge into a template
layer and an instance layer with provenance, and injects evidence into a
joint adjudication rather than terminating on the first matching item; RQ3
confirms the consequence---the knowledge types are redundant and none is
critical---which is what a comparison-based use of evidence predicts.

\begin{table*}[!t]
\caption{Comparison of representative methods in paired vulnerability detection. VulDelta distinguishes itself through a joint, difference-centric input representation, symmetric retrieval across a four-way hypothesis space, and evidence-constrained adjudication.}
\label{tab:novelty_comparison}
\centering\footnotesize
\renewcommand{\arraystretch}{1.2}
\begin{tabularx}{\textwidth}{@{}l c c c X@{}}
\toprule
\textbf{Method} & \textbf{Decision Object} & \textbf{Input Representation} & \textbf{Retrieval \& Hypothesis} & \textbf{Evidence Use} \\
\midrule
LineVul / UniXcoder & Single & Token embeddings & None / Binary & None \\
CoT & Single & Raw code & None / Binary & LLM reasoning \\
VulTrial & Single & Raw code & None / Multi-agent debate & Agent arguments \\
Vul-RAG & Single & Code + Semantics & Sequential / Check one-by-one & Cause/fix matching \\
\midrule
Joint Prompt & Pair & Concatenated code & None / Implicit & LLM reasoning \\
\textbf{VulDelta (Ours)} & \textbf{Pair} & \textbf{Diff + Behavior + Context} & \textbf{Symmetric / Four-way (H1--H4) incl. Same-Label} & \textbf{Evidence-constrained} \\
\bottomrule
\end{tabularx}
\end{table*}

Table~\ref{tab:novelty_comparison} summarizes the comparison. Even the simple
C1 baseline shows that joint input alone already helps; the significant
improvement from C1 to C5 (Section~\ref{sec:rq2}) confirms that the
synergistic combination of the difference-centric profile, four-hypothesis
symmetric retrieval, and evidence-constrained adjudication---not joint input
alone---addresses the directional security semantics.
\section{Method}
\label{sec:method}

\subsection{Problem Formulation and Notation}
\label{sec:formulation}

Let $P=(X,Y)$ be a pair of functions and $y_X,y_Y\in\{0,1\}$ their labels, with
$1$ denoting vulnerable. VulDelta outputs one hypothesis $h\in\mathcal H$, where
\begin{equation}
\mathcal H=\{\mathrm{H1}{=}(1,0),\ \mathrm{H2}{=}(0,0),\ \mathrm{H3}{=}(0,1),\ \mathrm{H4}{=}(1,1)\}.
\label{eq:hypotheses}
\end{equation}
The decision function $f$ maps a pair to a hypothesis, $f(P)\in\mathcal H$. We
write $\sigma$ for the swap operator, $\sigma(X,Y)=(Y,X)$, extended to
hypotheses by swapping coordinates: $\sigma(\mathrm{H1})=\mathrm{H3}$,
$\sigma(\mathrm{H2})=\mathrm{H2}$, $\sigma(\mathrm{H4})=\mathrm{H4}$.

\begin{definition}[Role equivariance]
\label{def:equivariance}
A paired detector is role-equivariant if $f(\sigma(P))=\sigma(f(P))$ for every
pair $P$.
\end{definition}

Role equivariance is not cosmetic: a non-equivariant detector can exploit
position---for example, by learning that the first snippet is usually
vulnerable---and its accuracy then reflects benchmark ordering rather than
code. We therefore randomize the X/Y assignment and design inference so that
swapping inputs permutes the four hypotheses and the evidence rather than
changing the decision.

The method uses three representations:
\begin{equation}
\Delta(X,Y)=(\texttt{CodeX},\texttt{CodeY},\texttt{ShareCode}),
\label{eq:diff}
\end{equation}
where \texttt{CodeX} and \texttt{CodeY} are the changed regions on each side
and \texttt{ShareCode} is the shared code; a bilateral behavior pair
$(\beta_X,\beta_Y)$ describing the security-relevant operation on each side;
and a shared context $\kappa$ describing when those operations are safe.
Together they form the role-neutral profile
\begin{equation}
q(P)=(\texttt{CodeX},\texttt{CodeY},\texttt{ShareCode},\beta_X,\beta_Y,\kappa).
\label{eq:profile}
\end{equation}
The profile contains no assignment of ``vulnerable'' or ``patched'' to $X$ or
$Y$; that assignment is what the adjudicator must infer. \textbf{We strictly
distinguish the \textit{Query Profile} \(q(P)\) from the \textit{Historical
Knowledge Base}. The input pair \(P=(X,Y)\) is unlabeled, so \(q(P)\) is
constructed exclusively from the code under test (diff extraction and
behavior summarization via LLM) and contains no external metadata such as CWE
IDs or CVE descriptions; the knowledge base is built offline from historical
vulnerability databases where the roles are known.}

\subsection{Overview}
\label{sec:overview}

\begin{figure*}[!t]
\centering
\includegraphics[width=.99\textwidth]{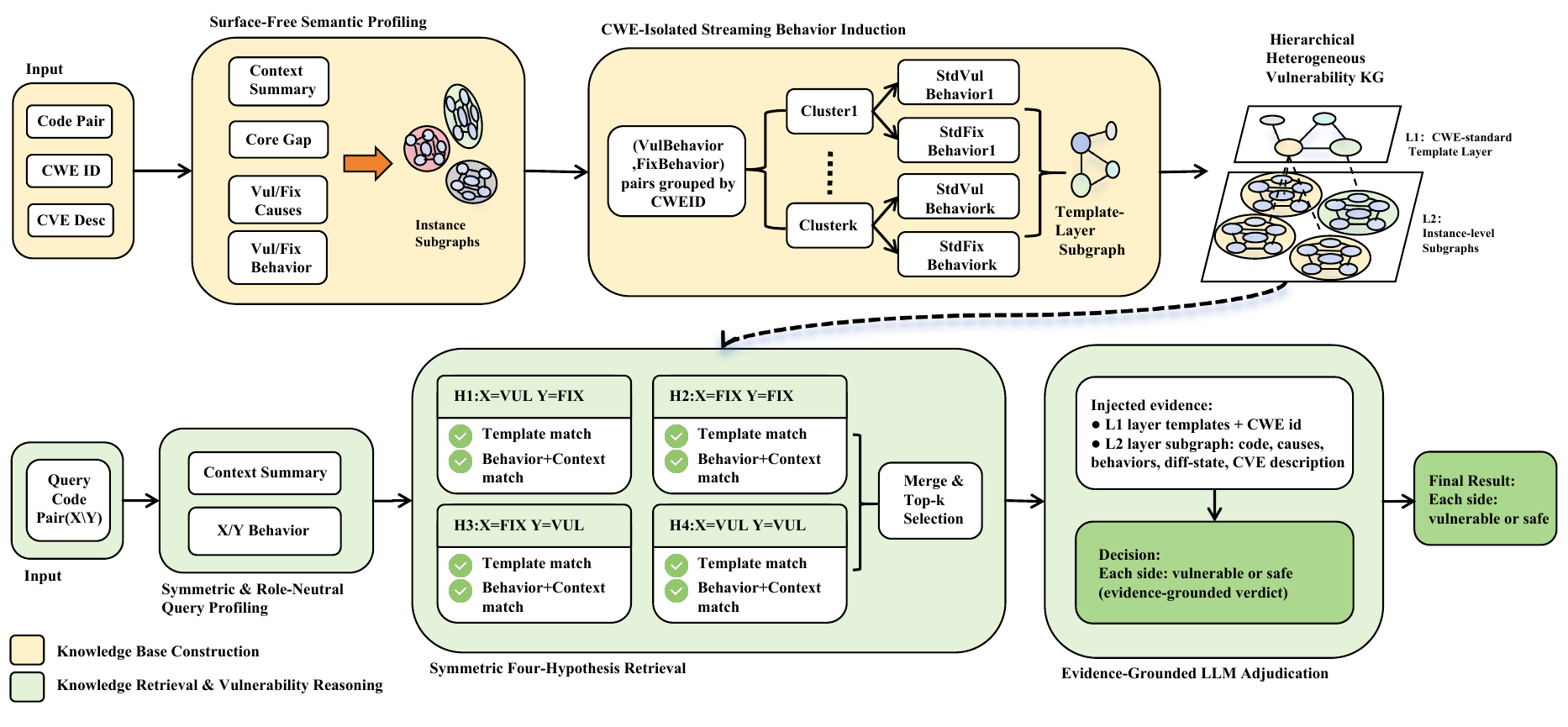}
\caption{Overall framework of VulDelta. The offline path builds a two-layer
knowledge graph from historical vulnerability--patch pairs; the online path
profiles the query pair, retrieves evidence symmetrically under four role
hypotheses, and adjudicates them in one inference pass.}
\label{fig:framework}
\end{figure*}

VulDelta returns one of the four decisions in Eq.~\eqref{eq:hypotheses}.
Fig.~\ref{fig:framework} shows the workflow: construct a role-neutral pair
profile, retrieve evidence symmetrically under the four hypotheses, and
adjudicate all hypotheses in one inference pass. The workflow realizes the
three requirements of Section~\ref{sec:requirements}: preserve direction (R1),
preserve the security semantics of the change (R2), and make historical
knowledge support comparison rather than replace it (R3).
Algorithm~\ref{alg:vuldelta} summarizes online inference.

\begin{algorithm}[!t]
\caption{VulDelta online inference}
\label{alg:vuldelta}
Here \textsc{MapRoleChannels} returns
H1$\mapsto(\mathrm{vul},\mathrm{fix})$,
H2$\mapsto(\mathrm{fix},\mathrm{fix})$,
H3$\mapsto(\mathrm{fix},\mathrm{vul})$,
H4$\mapsto(\mathrm{vul},\mathrm{vul})$.
\begin{algorithmic}[1]
\Require pair $(X,Y)$; graph $G=G_1\cup G_2$; budgets $k_t,k$
\Ensure hypothesis $h^\ast\in\mathcal H$
\State $(\texttt{CodeX},\texttt{CodeY},\texttt{ShareCode})\gets\Delta(X,Y)$
\State $\beta_X\gets\phi(\texttt{CodeX},\Delta)$;\ $\beta_Y\gets\phi(\texttt{CodeY},\Delta)$;\ $\kappa\gets\psi(\texttt{ShareCode},\Delta)$
\State $q\gets(\texttt{CodeX},\texttt{CodeY},\texttt{ShareCode},\beta_X,\beta_Y,\kappa)$
\ForAll{$h\in\mathcal H$}
    \State $(c_X^h,c_Y^h)\gets\Call{MapRoleChannels}{h}$
    \State $T_h\gets\Call{RankTemplates}{\beta_X,\beta_Y,c_X^h,c_Y^h,G_1,k_t}$
    \State $I_h\gets\Call{ExpandAndRank}{T_h,q,h,G_2}$
    \State $E_h\gets\Call{TopK}{I_h,k}$
\EndFor
\State $E\gets\Call{DedupAndMerge}{\{E_h\}}$
\State $h^\ast\gets\Call{Adjudicate}{q,E,\mathcal H}$;\ \Return $h^\ast$
\end{algorithmic}
\end{algorithm}

\subsection{Joint Role Attribution}
\label{sec:joint}

For every pair, VulDelta constructs the four hypotheses in
Eq.~\eqref{eq:hypotheses}. H1 and H3 cover opposite directions; H2 and H4
retain same-label outputs. Each hypothesis gathers evidence independently,
after which one inference pass assigns roles using the profile and all
candidate evidence. Direction is therefore part of the output space, not an
inference from two preassigned labels.

\textbf{Why four hypotheses.} A two-way formulation (``X is vulnerable''
versus ``X is patched'') can express direction only by assuming exactly one
side is vulnerable. Real review also contains pairs where both sides are
vulnerable (a partial fix) or both are patched (a refactor); the
four-hypothesis space keeps these outcomes representable. More importantly,
forcing a choice between only H1 and H3 can amplify a weak signal into a
confident but arbitrary direction. H2 and H4 serve as \textbf{structural
guardrails}: they allow the model to represent same-label outcomes without
forcing a directional claim when the evidence is ambiguous. Although our
empirical evaluation on PrimeVul strictly contains 1-vuln-1-patch pairs,
\textbf{RQ2 empirically demonstrates that removing H2/H4 degrades Pair-Acc by
2.30 points (Section~\ref{sec:rq2})}, proving their practical necessity in
enriching the evidence pool and stabilizing reasoning. At the retrieval level,
this is realized by channel folding in Section~\ref{sec:retrieval}.

\textbf{Symmetry.} Swapping $X$ and $Y$ permutes H1 with H3 and leaves H2 and
H4 fixed. The profile is built by the same procedure on both sides, and
retrieval under $\sigma(h)$ uses the same context and the swapped behavior
mapping. Consequently, the evidence for $\sigma(h)$ on $\sigma(P)$ is the
swapped version of the evidence for $h$ on $P$. If the adjudicator is
invariant to the order of the hypothesis list, the decision is
role-equivariant.

\begin{proposition}[Symmetry under a neutral profile]
\label{prop:symmetry}
If $q(P)$ is role-neutral and the retrieval score is symmetric in the two
behavior channels, then the evidence set for $\sigma(h)$ on $\sigma(P)$ is the
swap of the evidence set for $h$ on $P$; any order-invariant adjudicator is
role-equivariant.
\end{proposition}

A complete proof is provided in the Supplementary Material. The proposition
identifies the two places where asymmetry can enter---the profile and the
evidence order---and lets us control both. \textbf{We further provide an
empirical equivariance test in RQ1 (Section~\ref{sec:rq1}) to examine this
property.}

\subsection{Difference-Centric Representation}
\label{sec:representation}

\subsubsection{Diff-Anchored Security-Critical Code}
\label{sec:diff}

Line-level diff identifies changed regions and anchors \texttt{CodeX} and
\texttt{CodeY}, while \texttt{ShareCode} retains shared operational context.
This removes identical code irrelevant to the decision without discarding
invocation conditions, control flow, or resource states.
\texttt{CodeX}/\texttt{CodeY} support behavior extraction and become
\texttt{VulCode}/\texttt{FixCode} in historical instances, anchoring evidence
to difference locations; historical construction and online profiling use the
same procedure, avoiding a representation-granularity mismatch during
retrieval.

The partition assumes that the change is confined to a single file with
identifiable line-level modifications, the standard setting of paired
benchmarks such as PrimeVul. The assumption is not innocuous: a patch that
moves a check into a macro, a caller, or another file can leave
\texttt{ShareCode} without the condition that makes the change safe. We
analyze this boundary in the Supplementary Material and show in RQ4 that it
accounts for a small but diagnostic share of errors.

\begin{proposition}[Diff necessity]
\label{prop:diff}
If $X=Y$, no role direction is identifiable from the pair: $q(P)$ is invariant
under $\sigma$, and a role-equivariant adjudicator cannot prefer H1 over H3
(or H3 over H1). The justified outputs are H2 or H4.
\end{proposition}

A complete proof is provided in the Supplementary Material. Diff removes not
only unhelpful but potentially harmful tokens: the identical bulk makes both
directions equally plausible while distracting the model.

\subsubsection{Behavior and Context Representation}
\label{sec:behavior}

Diff establishes where code changes; Behavior and Context explain what changes
and why it matters. Given \texttt{CodeX}/\texttt{CodeY} and the diff, the LLM
produces bilateral Behavior descriptions of security-relevant operations, such
as adding a null check or replacing an error return with process termination;
application-specific identifiers are removed to support cross-sample
comparison. From \texttt{ShareCode} and the diff, it produces a shared Context
describing whether a guard checks the same pointer, covers every path, or
leaves aliases after resource release.

The three components answer different questions: \emph{location}
(\texttt{CodeX}, \texttt{CodeY}, \texttt{ShareCode}) tells the model what to
compare; \emph{operation} ($\beta_X$, $\beta_Y$) tells it what the change does
in security terms; and \emph{condition} ($\kappa$) tells it when the operation
is safe, including guard polarity, path coverage, aliasing, and lifetime.
Notice that $\beta_X$ and $\beta_Y$ are generated independently and
symmetrically---at this stage, the model has not been told which one is the
vulnerability and which one is the fix. Removing any one leaves a different
question unanswered: code alone invites surface matching, behavior alone can
describe an operation without its safety conditions, and context alone cannot
say what changed. This is why RQ2 tests the layers cumulatively.

\subsection{Two-Layer Historical Evidence}
\label{sec:graph}

\textit{Historical Knowledge Base.} The knowledge base is built offline from a
vulnerability database in which the vulnerable--patched relation is known,
unlike the unlabeled test query. We exploit that known directionality to build
a two-layer graph: an \emph{L2 instance layer} holding nine entity types per
historical pair (\texttt{VulBehavior}, \texttt{FixBehavior}, \texttt{Context},
\texttt{VulCause}, \texttt{FixCause}, \texttt{DiffState}, \texttt{CVEDesc},
\texttt{VulCode}, and \texttt{FixCode}), and an \emph{L1 template layer}
holding standardized \texttt{StdVulBehavior}/\texttt{StdFixBehavior} templates
with \texttt{CWEID} assignments. Behaviors and contexts act as retrieval keys,
whereas causes, difference states, and CVE descriptions serve as attribution
evidence and code entities anchor sources; \texttt{ClusterFrom} links every
template back to the instances that produced it, so L1 supplies the
abstraction that transfers across projects while L2 keeps the concrete
evidence that justifies a decision. Metadata such as CVE descriptions and CWE
IDs exists only in this historical layer. The complete entity and relation
schema, the construction pipeline (profiling, CWE-isolated streaming
clustering, quality controls), and the graph-schema figure are given in the
Supplementary Material.

\subsection{Symmetric Four-Hypothesis Retrieval}
\label{sec:retrieval}

For each test pair, the four hypotheses differ only in the role channel
assigned to each side; Context remains shared. Let
\(c_h(X),c_h(Y)\in\{\mathrm{vul},\mathrm{fix}\}\) denote the channel
assignment under hypothesis \(h\):
\[
\begin{array}{c|cc}
h & c_h(X) & c_h(Y)\\\hline
\mathrm{H1} & \mathrm{vul} & \mathrm{fix}\\
\mathrm{H2} & \mathrm{fix} & \mathrm{fix}\\
\mathrm{H3} & \mathrm{fix} & \mathrm{vul}\\
\mathrm{H4} & \mathrm{vul} & \mathrm{vul}
\end{array}
\]
H1 and H3 are the two opposite patch directions; H2 and H4 collapse both
sides onto the \texttt{fix} channel and the \texttt{vul} channel, respectively,
to represent same-label outcomes. Layer~1 ranks
\texttt{StdVulBehavior}/\texttt{StdFixBehavior} by the channel-mapped
bilateral similarity in Eq.~\eqref{eq:template_score} and expands the
top-\(k_t\) templates through \texttt{ClusterFrom}. Layer~2 computes instance
behavior and context similarities and ranks candidate subgraphs with the
template score. Results remain hypothesis-specific until merging; the global
top-\(k\) subgraphs retain their source hypotheses and three scores as
direction-traceable evidence. The template score is
\begin{equation}
S_{\mathrm{std}}(h)=\frac{1}{2}\left[
\cos\!\left(\beta_X,\tau_{c_h(X)}\right)
+
\cos\!\left(\beta_Y,\tau_{c_h(Y)}\right)
\right],
\label{eq:template_score}
\end{equation}
where \(\tau_{\mathrm{vul}},\tau_{\mathrm{fix}}\) are a template's
standardized behaviors. For H1 and H3, Eq.~\eqref{eq:template_score} reduces
to the usual vul/fix pair comparison: H1 compares \(X\) to
\(\tau_{\mathrm{vul}}\) and \(Y\) to \(\tau_{\mathrm{fix}}\), while H3 does the
opposite. For H2, both \(X\) and \(Y\) are compared to \(\tau_{\mathrm{fix}}\);
for H4, both are compared to \(\tau_{\mathrm{vul}}\). Thus H2/H4 score a
template by how well it explains a pair that is entirely patched or entirely
vulnerable, rather than forcing one side into a vul channel and the other into
a fix channel. The instance score combines template, behavior, and context
similarity:
\begin{equation}
\begin{aligned}
\mathrm{SumScore}(h,e)={}&s_1\,\mathrm{Score}_{\mathrm{stdBehavior}}(h,e)\\
&+s_2\,\mathrm{Score}_{\mathrm{Behavior}}(h,e)\\
&+s_3\,\mathrm{Score}_{\mathrm{Context}}(e),
\end{aligned}
\label{eq:sumscore}
\end{equation}
where \(s_1,s_2,s_3\ge 0\). In our implementation, we set \(s_1=s_2=s_3=1\),
using an unweighted sum. We deliberately avoid tuning these weights: the
ablation subset is small (87 pairs), and tuning three continuous weights on
such a small sample risks overfitting, while
Section~\ref{sec:rq3} shows that the knowledge types are functionally
redundant, so performance is not highly sensitive to the exact weighting
scheme. This equal-weight choice keeps retrieval transparent and directly
reproducible. \textbf{Importantly, retrieval relies exclusively on
standardized behaviors and contexts; no CWE/CVE metadata from the test set is
used, as it is unavailable at inference time.} Note that
\(\mathrm{Score}_{\mathrm{Context}}(e)\) does not depend on \(h\), because the
shared context \(\kappa\) remains identical across all four hypotheses; only
the behavior channels are assigned differently by \(c_h(X)\) and \(c_h(Y)\).
For an instance \(e\), let \(\beta_{e,\mathrm{vul}}\) and
\(\beta_{e,\mathrm{fix}}\) denote its \texttt{VulBehavior} and
\texttt{FixBehavior}; the behavior term is
\begin{equation}
\begin{aligned}
\mathrm{Score}_{\mathrm{Behavior}}(h,e)
=\frac{1}{2}\Bigl[&
  \cos\!\left(\beta_X,\beta_{e,c_h(X)}\right) \\
&+\cos\!\left(\beta_Y,\beta_{e,c_h(Y)}\right)
\Bigr]
\end{aligned}
\label{eq:behavior_score}
\end{equation}
and \(\mathrm{Score}_{\mathrm{stdBehavior}}(h,e)\) is computed analogously
using the instance's standardized behavior entities. For H2 and H4, both sides
use the same channel, so these terms reduce to comparing both sides against
the instance's fix or vul behavior.

\textit{Normalization and merging.} All similarity terms in
Eq.~\eqref{eq:sumscore} are cosine similarities between CodeBERT embeddings,
truncated to $[0,1]$, with no additional scaling. When a historical instance
is retrieved under several hypotheses, it is kept once, under its
highest-scoring hypothesis together with that hypothesis's provenance and
scores; the merged pool is then sorted by SumScore and the global top-$k$ is
passed to adjudication. Deduplication and tie-breaking rules are specified in
the Supplementary Material.

\textbf{Complexity.} Embeddings are computed offline. Online retrieval costs
$O(|\mathcal T|)$ template comparisons and $O(k_t|\mathcal I|)$ instance
comparisons per hypothesis; with four hypotheses and fixed $k_t,k$, this is a
small constant factor over single-hypothesis retrieval, and the dominant
online cost is adjudication.

\subsection{Evidence-Constrained Joint Inference}
\label{sec:inference}

The final input to the LLM consists of two strictly segregated parts: (1) the
\textbf{Query Profile} \(q(P)\), which contains the test code, bilateral
behaviors, and shared context; and (2) the \textbf{Retrieved Historical
Evidence}, which includes templates, instance behaviors, contexts, causes,
difference states, and \textbf{historical} CWE/CVE descriptions. \textbf{Because
the Query Profile itself contains no ground-truth CWE/CVE labels, the CWE/CVE
texts in the retrieved evidence cannot function as a direct label shortcut for
the test pair.} Instead, they serve as background knowledge to help the LLM
understand the vulnerability mechanism of the retrieved cases.

The LLM compares H1--H4 in one pass and outputs a role combination. Three
prompt constraints prevent evidence from becoming a label in disguise. First,
each retrieved item states the hypothesis under which it was retrieved and its
three similarity scores, so the model can discount weakly related evidence.
Second, inapplicable examples say nothing about safety: the absence of a
matching template is not evidence of safety, and its presence is not evidence
of vulnerability. Third, the model must cite the target lines supporting its
chosen direction; a decision that cannot be tied to a changed region or risk
condition triggers a verdict-only retry. The model returns a fixed JSON schema
containing the predicted labels (\texttt{x\_label}, \texttt{y\_label}) and the
reasoning path. The system extracts the JSON block using bracket matching and
parses it into the final verdict. To ensure robustness, network-level API
calls are wrapped with exponential backoff retries; if the JSON is ultimately
unparseable, the pipeline logs the raw response for offline auditing rather
than crashing. \textit{The full prompt template and parsing rules are provided
in the Supplementary Material.}

A sequential strategy that stops at the first confirming item is cheap but
brittle: a single cause--fix match can determine the output, and the remaining
hypotheses are never tested. VulDelta presents all four hypotheses and the
aggregated evidence together (merged and deduplicated across hypotheses), so
the decision reflects relative support rather than retrieval order.

\textbf{Budget definitions.} Retrieval budgets ($k_t{=}3$ templates, $k{=}5$
merged instances, top-3 rendered in full) and merging/dedup rules are
specified in the Supplementary Material.
\section{Experiments}
\label{sec:experiments}

Our evaluation asks four questions. \textbf{RQ1}: Does joint role attribution improve paired detection over representative baselines? \textbf{RQ2}: Which framework stage contributes, and how much? \textbf{RQ3}: Which knowledge types matter, are their contributions redundant, and what do they cost? \textbf{RQ4}: What do the remaining errors look like, and where do they originate?

\subsection{Dataset and Splits}
\label{sec:dataset}

We evaluate on PrimeVul \cite{ding2025vulnerability}, which contains 175,797 training functions (4,862 vulnerable; 170,935 benign) and 23,948 validation functions (593 vulnerable; 23,355 benign). Following VulTrial \cite{widyasari2026trial}, we use its paired subset of highly similar vulnerable/patched functions, typically with less than 20\% functional difference: 3,789 training, 480 validation, and 435 test pairs. The complete training set constructs the knowledge graph, and all methods are evaluated on the complete test set. No test sample enters the knowledge base; test pairs serve only as online queries, and all baselines use the same splits.

\textbf{Data Deduplication and Leakage Prevention.} PrimeVul enforces strict data isolation via MD5-hash-based deduplication on normalized code (removing formatting differences) and a chronological 80/10/10 split by commit date; crucially, \textbf{samples from the same commit are never split across training, validation, or test sets}. Following this exact split, our evaluation has no temporal or commit-level leakage.

The vulnerable/patched assignment to X/Y is randomly shuffled for every pair under a fixed seed, and all methods receive identically ordered inputs, so position order cannot serve as a decision cue. PrimeVul provides only vulnerable--patched pairs, so our evaluation covers the directional H1/H3 cases; H2/H4 remain in the output space but cannot be correct on this benchmark, and Pair-Acc therefore measures directional H1/H3 discrimination rather than the full four-way space. This boundary is a property of the benchmark, not of the method. \textbf{As RQ2 shows, however, H2/H4 during retrieval and reasoning are structurally essential for optimal directional accuracy.}

\begin{table}[!t]
\caption{Dataset statistics for the PrimeVul paired benchmark.}
\label{tab:dataset}
\centering\footnotesize
\renewcommand{\arraystretch}{1.08}
\begin{tabularx}{\columnwidth}{@{}l r r r@{}}
\toprule
\textbf{Split} & \textbf{Pairs} & \textbf{Functions} & \textbf{Use} \\
\midrule
Training & 3,789 & 7,578 & Knowledge-graph construction \\
Validation & 480 & 960 & Development and prompt tuning \\
Test & 435 & 870 & All reported results \\
\midrule
Total & 4,704 & 9,408 & --- \\
\bottomrule
\end{tabularx}
\end{table}

\subsection{Baselines}
\label{sec:baselines}

Table~\ref{tab:baselines} lists five representative baselines spanning deep learning, direct LLM reasoning, retrieval augmentation, and multi-agent debate. All LLM-based methods (CoT, Vul-RAG, VulTrial, and VulDelta) use Qwen3.8-Max and identical splits.

\begin{table}[!t]
\caption{Baseline methods. "Role" indicates whether the method decides the pair jointly or combines two single-snippet decisions.}
\label{tab:baselines}
\centering\footnotesize
\renewcommand{\arraystretch}{1.10}
\begin{tabularx}{\columnwidth}{@{}l >{\raggedright\arraybackslash}p{.24\columnwidth} >{\raggedright\arraybackslash}X >{\centering\arraybackslash}p{.14\columnwidth}@{}}
\toprule
\textbf{Method} & \textbf{Category} & \textbf{Approach} & \textbf{Role} \\
\midrule
LineVul & Deep learning & Transformer-based function- and line-level prediction \cite{fu2022linevul} & Single \\
UniXcoder & Deep learning & Cross-modal pretrained code representation \cite{guo2022unixcoder} & Single \\
CoT & LLM + reasoning & Direct chain-of-thought verdict for each snippet & Single \\
Vul-RAG & LLM + retrieval & Distilled functional semantics, causes, and fixes \cite{du2026vulrag} & Single \\
VulTrial & LLM + multi-agent & Mock-court debate and committee verdict \cite{widyasari2026trial} & Single \\
Joint Prompt & LLM + direct reasoning & Single prompt evaluating the pair simultaneously & \textbf{Joint} \\
\bottomrule
\end{tabularx}
\end{table}

For deep-learning baselines, we follow their original optimal hyperparameters or use official checkpoints. For all LLM-based baselines and VulDelta, we enforce strict fairness controls: identical backbone (Qwen3.8-Max), identical training/validation/test splits, identical maximum token budget, and decoding temperature 0. We reproduce Vul-RAG on PrimeVul using its knowledge representation, retrieval workflow, and exact prompt templates, with a knowledge base built from the complete training set and the retrieval top-$k$ settings specified in the original paper. VulTrial is reproduced with the same backbone while preserving its agent roles and debate procedure. All reproduction scripts, hyperparameters, and prompt files are released with the artifact. We introduce a Joint Prompt baseline to represent the naive joint decision structure: it forces the model to output the combined roles in one pass but lacks difference representation and external knowledge, thereby serving as a lower-bound control for the joint attribution paradigm.

\subsection{Implementation Details}
\label{sec:implementation}

Qwen3.8-Max performs entity extraction, streaming clustering, and inference. Each CWE has at most $K=5$ clusters, initialized with 10 pairs; summaries are re-induced every five samples. Clustering and inference use temperature 0 and a fixed seed. CodeBERT \cite{feng2020codebert} embeddings compute retrieval similarity. The template budget is $k_t=3$ and the evidence budget is $k=5$; at most three historical examples are shown per pair, the diff is truncated at 60 lines, and each instance subgraph contributes at most 32 entities. Hypothesis results are merged and deduplicated before global top-$k$ selection. Experiments use Ubuntu 22.04.5 LTS, 30 GB RAM, and three RTX 4090 24 GB GPUs; Qwen3.8-Max is accessed through an API.

\textbf{Cost and Caching.} Offline knowledge-graph construction is a one-time cost. Online testing requires four LLM calls per pair: three for preprocessing (diff, context, behaviors) and one for adjudication. Retrieval uses local embeddings (zero LLM calls). For comparison, C0 requires two calls, C1 requires one. We implement a \textbf{disk cache} for preprocessing and inference; identical prompts skip redundant calls, significantly reducing wall-clock latency. The full framework consumes 9,347 tokens per pair (Table~\ref{tab:rq3}). Artifacts and complete prompts are available at \url{https://anonymous.4open.science/r/mjyproject-8928}.

\subsection{Metrics and Protocol}
\label{sec:exp_metrics}

We follow the notation of Section~\ref{sec:formulation}. The primary metric is \textbf{Pair-Acc}: the fraction of pairs on which both snippets are assigned their correct roles simultaneously. We also report function accuracy (Acc), precision (P), recall (R), and F1. A large Acc$-$Pair gap indicates that a method classifies individual functions well but fails to assign the direction of the pair (Proposition~\ref{prop:collapse}).

All proportion metrics are reported with Wilson 95\% confidence intervals. Differences between configurations are assessed with exact McNemar tests and paired-bootstrap intervals. For the manual error study, two annotators label the first failing stage, and we report Cohen's $\kappa$. Full metrics, confidence intervals, and $p$-values for RQ2 and RQ3 are provided in the Supplementary Material.

\textbf{Ablation subset.} RQ2 and RQ3 use 87 pairs, 20\% of the test set. To ensure unbiased evaluation, this subset was selected \textbf{solely based on pre-evaluation metadata}---specifically, a greedy procedure maximizing the diversity of code complexity (lines of code) and structural characteristics---\textbf{without accessing any test ground-truth labels or model prediction outcomes}. The subset was fixed and frozen before any ablation experiments were run. RQ1 and RQ4 use all 435 pairs.

\subsection{Experimental Procedure}
\label{sec:procedure}

RQ1 compares all methods under the same backbone and splits. RQ2 decomposes the framework into \textbf{six cumulative stages C0--C5}, from independent judgment to the full framework; RQ3 removes one knowledge type at a time under an end-to-end protocol; RQ4 categorizes errors and attributes reversals to the first failing stage. Exact configurations, removal protocol, and annotation categories are specified in the Supplementary Material to keep the body focused on results.
\subsection{RQ1: Effectiveness in Paired Detection}
\label{sec:rq1}

\textbf{VulDelta achieves 84.60\% Pair-Acc}, 4.18 times Vul-RAG's 20.23\%, an improvement of 64.37 percentage points. Table~\ref{tab:overall} reports the complete-test-set metrics, including the gap between function accuracy and Pair-Acc.

\begin{table*}[!t]
\caption{Paired-detection performance on the complete test set (435 pairs). The last column is Acc$-$Pair-Acc; a large gap indicates that a method classifies individual functions well but fails to assign the direction of the pair.}
\label{tab:overall}
\centering\small
\renewcommand{\arraystretch}{1.06}
\begin{tabularx}{\textwidth}{@{}l *{5}{>{\centering\arraybackslash}X} >{\centering\arraybackslash}X@{}}
\toprule
\textbf{Method} & \textbf{Pair-Acc} & \textbf{Acc} & \textbf{P} & \textbf{R} & \textbf{F1} & \textbf{Acc$-$Pair} \\
\midrule
LineVul$^{\S}$ & 0.91 & 50.6 & 51.0 & 22.0 & 30.7 & 49.7 \\
LineVul$^{\ddag}$ & 1.61 & 9.1 & 50.0 & 10.0 & 16.7 & 7.5 \\
UniXcoder$^{\dag}$ & 0.92 & 52.11 & 52.0 & 7.0 & 12.3 & 51.2 \\
UniXcoder$^{\ddag}$ & 1.37 & 50.3 & 50.0 & 96.0 & 65.75 & 48.9 \\
CoT & 12.64 & 54.48 & 52.67 & 88.28 & 66.1 & 41.8 \\
Vul-RAG$^{\star}$ & 20.23 & 57.01 & 57.59 & 57.01 & 57.3 & 36.8 \\
VulTrial$^{\star}$ & 20.23 & 56.9 & 58.9 & 45.8 & 51.5 & 36.7 \\
Joint Prompt & 71.72 & 73.79 & 72.45 & 76.78 & 74.55 & 1.34 \\
\textbf{VulDelta} & \textbf{84.60} & \textbf{84.83} & \textbf{84.83} & \textbf{84.83} & \textbf{84.83} & \textbf{0.23} \\
\bottomrule
\end{tabularx}

\vspace{2pt}\footnotesize
$^{\star}$~Vul-RAG and VulTrial happen to share the same Pair-Acc (20.23\%);
this is a coincidence of the two runs, not a transcription error.\dag~Fine-tuned on full PrimeVul train.\ddag~Fine-tuned on paired PrimeVul train.\S~Fine-tuned model from prior work~\cite{fu2022linevul}.
\end{table*}

\begin{figure}[!t]
\centering
\includegraphics[width=.96\columnwidth]{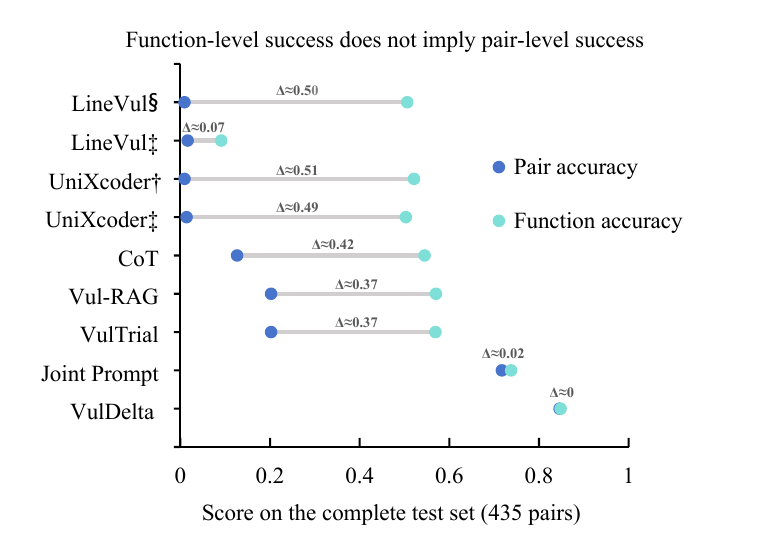}
\caption{RQ1: function accuracy (light) versus pair accuracy (dark). The gap is the score-collapse predicted by Proposition~\ref{prop:collapse}: methods that decide each snippet independently classify functions far better than they discriminate pairs.}
\label{fig:rq1}
\end{figure}

As shown in Table~\ref{tab:overall}, deep-learning and LLM baselines suffer from severe score collapse. The four fine-tuned detectors obtain function accuracy between 0.09 and 0.52, yet their pair accuracy remains below 1.61\%. While LLM reasoning improves results, CoT reaches 12.64\%, and enhanced methods like Vul-RAG and VulTrial reach 20.23\%.

\textbf{The gain of joint prompting.} Formulating the task as a single joint prompt (\textbf{Joint Prompt}) fundamentally shifts the paradigm, boosting Pair-Acc to \textbf{71.72\%}. However, it still fails on roughly 28\% of the pairs because it lacks focused difference representations and symmetric evidence. The Acc$-$Pair gap drops to 2.07 for Joint Prompt, compared to 36.8 for Vul-RAG.

\textbf{The gain of difference-centric evidence.} VulDelta closes this remaining gap by achieving \textbf{84.60\%} (+12.88 pp over Joint Prompt), at a higher token cost of 9,347 tokens per pair (6.7$\times$ that of Joint Prompt). The Acc$-$Pair gap drops further to 0.23 for VulDelta, confirming that the difference profile and knowledge retrieval not only push the upper bound but also stabilize directional consistency.

\textbf{Empirical robustness under input permutation.} Proposition~\ref{prop:symmetry} guarantees that an ideal role-equivariant detector swaps its predictions (H1 $\leftrightarrow$ H3) when $X$ and $Y$ are exchanged. Re-running the full pipeline on swapped inputs, aggregate Pair-Acc stays stable (85.06\% vs.\ 84.60\%). Instance-level equivariance is imperfect---only about two thirds of original H1 predictions flip to H3 under swapping---which reveals an inherent \emph{positional bias} of the underlying LLM: it over-predicts the first snippet ($X$) as vulnerable (H1 predicted 256 times vs.\ H3 177 times in the original order). Because our profile and retrieval are symmetric, this bias is largely neutralized: pairs falsely predicted as H1 in the original order become correct after swapping, when the X-preference aligns with the new ground truth. Symmetric evidence (diff, bilateral behaviors, and context) therefore keeps overall pair accuracy stable across permutations despite imperfect instance-level equivariance.

\textbf{Takeaway.} \textbf{RQ1: joint role attribution is highly effective, and VulDelta significantly outperforms both independent and naive joint baselines.}

\subsection{RQ2: Contribution of Framework Stages}
\label{sec:rq2}

\begin{figure}[!t]
\centering
\includegraphics[width=\columnwidth]{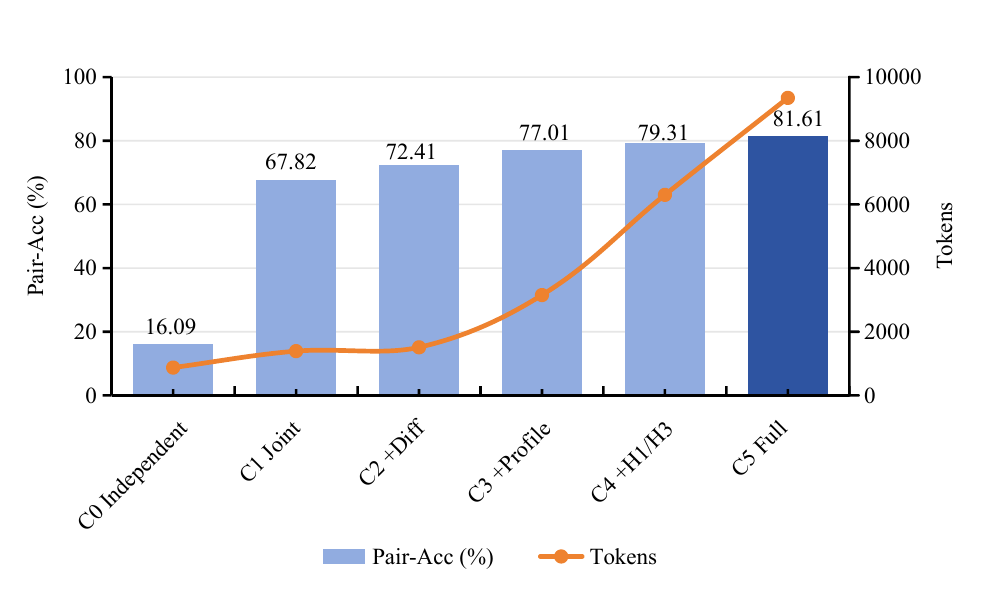}
\caption{RQ2 stage-wise ablation (87-pair subset): Pair-Acc (bars, left axis) and average tokens per pair (dashed line, right axis). The step-wise construction reveals that while token cost increases at each stage, the Pair-Acc consistently improves. The C4$\rightarrow$C5 transition highlights the necessity of the complete four-hypothesis space.}
\label{fig:rq2}
\end{figure}

RQ2 and RQ3 share the 87-pair subset. The baseline (\textbf{C5 Full}) Pair-Acc is 81.61\%, slightly below the complete-test-set 84.60\%, indicating a mildly harder subset. Table~\ref{tab:rq2} and Fig.~\ref{fig:rq2} report the \textbf{six} stages.

\begin{table}[!t]
\caption{RQ2 stage-wise ablation (87-pair subset). $\Delta$ is computed against C5; full metrics, Wilson intervals, and McNemar $p$ are in the Supplementary Material. Since adding a component also increases prompt length and inference budget, stage-wise increments reflect both the mechanism and the additional computation, and are read as directional evidence rather than isolated causal effects.}
\label{tab:rq2}
\centering\footnotesize
\renewcommand{\arraystretch}{1.02}
\begin{tabularx}{\columnwidth}{@{}l >{\centering\arraybackslash}X >{\centering\arraybackslash}X >{\centering\arraybackslash}X@{}}
\toprule
\textbf{Config} & \textbf{Pair-Acc} & \textbf{$\Delta$ vs C5 (pp)} & \textbf{Tokens} \\
\midrule
C0 Independent & 16.09 & $-$65.52 & 874 \\
C1 Joint & 67.82 & $-$13.79 & 1391 \\
C2 +Diff & 72.41 & $-$9.20 & 1511 \\
C3 +Profile & 77.01 & $-$4.60 & 3152 \\
C4 +H1/H3 & 79.31 & $-$2.30 & 6300 \\
C5 Full (+H2/H4) & \textbf{81.61} & --- & 9347 \\
\bottomrule
\end{tabularx}
\end{table}

\textbf{Independent judgment structurally fails on the paired task.} C0 attains 55.17\% function accuracy, yet its pair consistency collapses to 16.09\%: two independent verdicts on near-identical code tend to agree and thereby fail the pair. The C0$\rightarrow$C1 leap of $+$51.73 points is highly significant (McNemar $p<0.001$). Joint attribution therefore changes the task from two point classifications into one relational decision.

\textbf{The representation and retrieval layers show steady point-estimate increments.} From C1 to C4, each component adds a positive margin: Diff (C1$\rightarrow$C2, $+$4.6), Profile (C2$\rightarrow$C3, $+$4.6), and introducing knowledge retrieval restricted to H1/H3 (C3$\rightarrow$C4, $+$2.3). These layers act on different facets of the security question: Diff locates \emph{where} the critical change is, the profile abstracts \emph{what} operation changed and under which risk conditions, and knowledge supplies historical instances to validate the pattern. The joint-attribution gain (C0$\rightarrow$C1) and the full-framework gain over joint-only (C1$\rightarrow$C5) are statistically significant.

\textbf{The necessity of the complete four-hypothesis space.} The C4$\rightarrow$C5 transition reveals the empirical value of the same-label hypotheses (H2/H4). Given that PrimeVul strictly contains 1-vulnerable-1-patched pairs and H2/H4 can only appear as errors (P-B/P-V) in the final prediction, one might expect H2/H4 to be redundant; our direct ablation refutes this. Forcing the model to evaluate only H1/H3 (C4) causes Pair-Acc to drop by \textbf{2.30 percentage points} (from 81.61\% to 79.31\%), despite saving roughly 3,000 tokens.

H2/H4 thus act as \textbf{structural guardrails} rather than final labels. First, they expand the retrieval space: prompting the model to consider ``both vulnerable'' or ``both patched'' enriches the evidence pool for both snippets. Second, they prevent \textbf{forced directional guessing}: when evidence is ambiguous, a model restricted to H1/H3 must arbitrarily choose a direction, whereas H2/H4 let it calibrate its confidence and better delineate the boundaries of the directional hypotheses. The complete four-way space is therefore not a theoretical luxury but a practical necessity for robust performance.

\textbf{Takeaway.} \textbf{RQ2: the decision structure is the dominant lever, and a complete hypothesis space is essential for stability.}

\subsection{RQ3: Contribution and Cost of Knowledge Types}
\label{sec:rq3}

\textbf{Knowledge Graph Quality.} Before evaluating the knowledge types, we verified the reliability of the LLM-generated knowledge base. Manual inspection of 50 random historical pairs showed that the extraction accuracy for \texttt{Behavior} and \texttt{Context} is \textbf{92.0\%} and \textbf{90.0\%}, respectively. Clustering is strictly isolated by CWE to guarantee intra-cluster consistency, and the \texttt{ClusterFrom} relation achieves \textbf{100\% coverage} for all historical instances.

\begin{figure}[!t]
\centering
\includegraphics[width=\columnwidth]{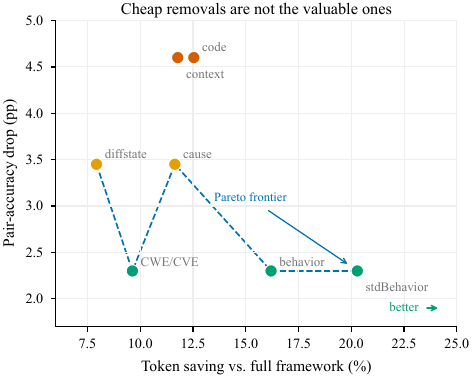}
\caption{RQ3 cost--efficiency trade-off: token savings per pair versus Pair-Acc drop for each knowledge-type removal (percentages relative to the 9,347-token baseline). Lower-right points are better: they save more tokens at a lower accuracy cost.}
\label{fig:rq3}
\end{figure}

Table~\ref{tab:rq3} and Fig.~\ref{fig:rq3} report the eight end-to-end configurations, ordered by $\Delta$Pair-Acc; every removal degrades performance.

\begin{table}[!t]
\caption{RQ3 knowledge-type ablation (87-pair subset). $\Delta$ is computed against the full framework; full metrics, Wilson intervals, and McNemar $p$ are in the Supplementary Material. As in Table~\ref{tab:rq2}, removing a knowledge type also reduces prompt length and inference cost, so the reported drops reflect both the evidence type and the reduced computation and are read as directional evidence rather than isolated causal effects.}
\label{tab:rq3}
\centering\footnotesize
\renewcommand{\arraystretch}{1.02}
\begin{tabularx}{\columnwidth}{@{}>{\raggedright\arraybackslash}p{.30\columnwidth} >{\centering\arraybackslash}X >{\centering\arraybackslash}X >{\centering\arraybackslash}X@{}}
\toprule
\textbf{Removed type} & \textbf{Pair-Acc} & \textbf{$\Delta$ (pp)} & \textbf{Tokens} \\
\midrule
--- (full) & \textbf{81.61} & --- & 9347 \\
stdBehavior & 79.31 & $-$2.30 & 7451 \\
behavior & 79.31 & $-$2.30 & 7833 \\
CWE/CVE & 79.31 & $-$2.30 & 8447 \\
cause & 78.16 & $-$3.45 & 8259 \\
diffstate & 78.16 & $-$3.45 & 8606 \\
context & 77.01 & $-$4.60 & 8246 \\
code & 77.01 & $-$4.60 & 8175 \\
\bottomrule
\end{tabularx}
\end{table}

\textbf{Every knowledge type contributes; none is critical.} Removing any type degrades Pair-Acc by 2.3--4.6 points. The drops are uniform: the largest (code, context; $-$4.60) and smallest (stdBehavior, behavior, CWE/CVE; $-$2.30) differ by only two pairs.

\textbf{Redundancy makes the framework robust.} The marginal drops of the seven knowledge types sum to roughly 23.0 points---far exceeding the total gain of knowledge injection measured in RQ2 ($+$6.90). This super-additivity indicates that the knowledge types are functionally overlapping and mutually substitutable: when one type is absent, the remaining evidence still recovers most pairs. Redundancy is highly desirable for robustness, as an imperfect LLM-generated graph does not create a single point of failure. Masking historical code or context incurs the largest drops, marking them as the most valuable evidence types and the last candidates for compression.

\textbf{Cost and statistical reliability.} The full framework consumes 9,347 tokens per pair. Standardized templates are the best compression target: trimming their injection saves at least $\sim$1,900 tokens ($\sim$20.3\%) at a modest cost of 2.3 points. Compressing instance behaviors saves another $\sim$16.2\% at the same cost. On the 87-pair subset, a 2--4-pair gap cannot reach conventional significance (every McNemar $p{\geq}0.157$). We frame these as directional findings: the knowledge types are collectively necessary, and the drop ranking is systematic rather than noise.

\textbf{Noise robustness under random corruption.} The knowledge graph is LLM-generated and inherently contains noise. Although the manual check confirmed high accuracy, we further stress-tested the system by injecting \textbf{20\% random entity noise} (randomly replacing 20\% of the retrieved contexts or behaviors with irrelevant entities). The Pair-Acc only dropped from 81.61\% to \textbf{77.01\%}. This minimal degradation demonstrates that the evidence-constrained joint inference successfully tolerates noisy nodes; the multi-dimensional scoring and the functional redundancy of the evidence types prevent a single hallucinated entity from derailing the final decision.

\textbf{Takeaway.} \textbf{RQ3: the graph is robust to noise but not free to remove.}

\subsection{RQ4: Error Distribution and Cause Attribution}
\label{sec:rq4}

\begin{figure*}[!t]
\centering
\includegraphics[width=\textwidth]{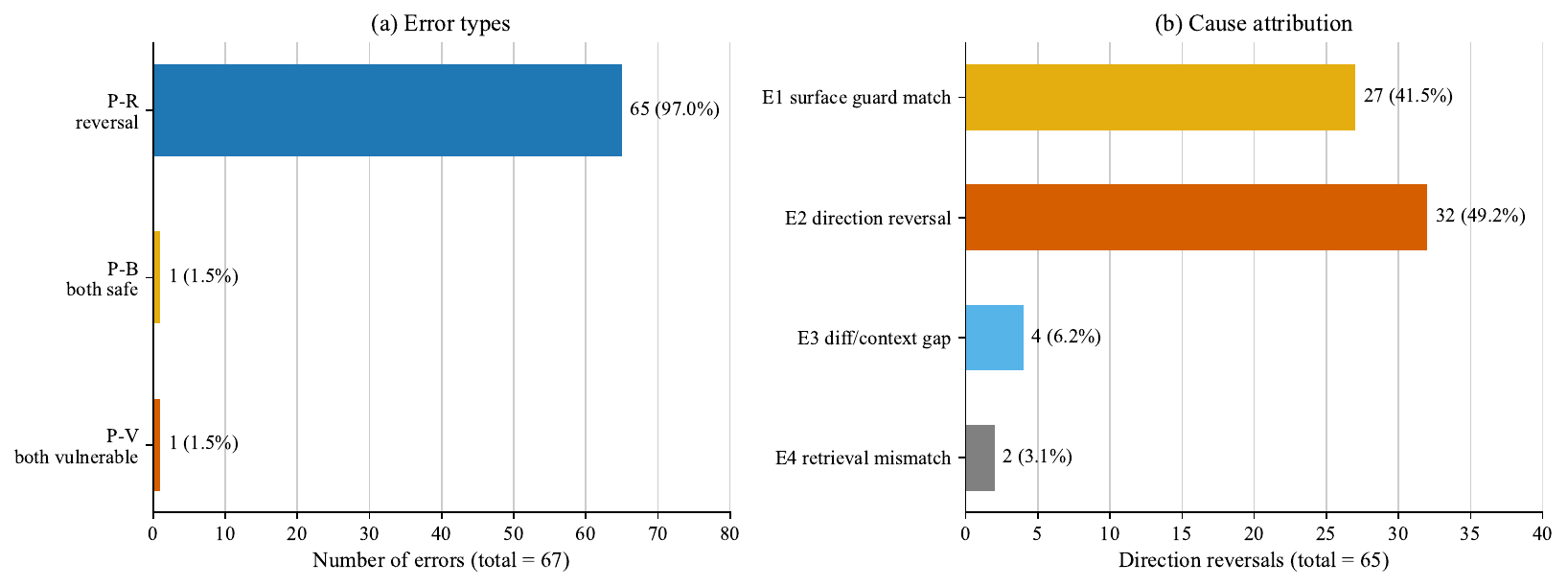}
\caption{RQ4: error distribution (left) and manual cause attribution of the 65 direction reversals (right). Direction reversal dominates, and most reversals originate in directional security semantics rather than retrieval.}
\label{fig:rq4}
\end{figure*}

Among the 67 complete-test-set errors, \textbf{65 are direction reversals (P-R, 97.0\%)}; P-B and P-V each occur once (1.5\%). Only 3.0\% are same-label errors (Fig.~\ref{fig:rq4}). VulDelta rarely collapses both sides into one label; its dominant remaining challenge is assigning the correct direction.

To understand the 65 P-R cases, two authors independently inspected their inference traces, assigning each to the first stage that determined the reversal (Cohen's $\kappa=0.86$). Table~\ref{tab:error_cause_summary} reports four dominant causes: \textbf{E1} (surface repair/guard-pattern matching), \textbf{E2} (security-condition/ownership/type direction reversal), \textbf{E3} (diff-anchor/context incompleteness), and \textbf{E4} (retrieval-evidence mismatch).

\begin{table}[!t]
\caption{Manual cause attribution of the 65 P-R errors.}
\label{tab:error_cause_summary}
\centering\small
\renewcommand{\arraystretch}{1.06}
\begin{tabularx}{\columnwidth}{@{}p{.05\textwidth} X p{.08\textwidth}@{}}
\toprule
\textbf{Cause} & \textbf{Definition} & \textbf{Count (\%)} \\
\midrule
E1 & Surface repair/guard-pattern matching & 27 (41.5\%) \\
E2 & Security-condition/ownership/type direction reversal & 32 (49.2\%) \\
E3 & Diff-anchor/context incompleteness & 4 (6.2\%) \\
E4 & Retrieval-evidence mismatch & 2 (3.1\%) \\
\midrule
 & \textbf{Total} & \textbf{65 (100\%)} \\
\bottomrule
\end{tabularx}
\end{table}

\textbf{Analysis.} Direction reversal is not mainly a retrieval problem (E4 is only 3.1\%) and not merely surface-pattern matching (E1 is 41.5\%). E2 is the largest cause (49.2\%): the model correctly attends to the changed operation but assigns its security direction backwards. E1 and E2 together account for 90.8\% of reversals, confirming that the bottleneck is \emph{directional security semantics}: the model recognizes the repair pattern but fails to test whether the operation is safe under current conditions.

\textbf{Takeaway.} \textbf{RQ4: the next frontier is directional security semantics, not graph coverage.}
\section{Discussion}
\label{sec:discussion}

\subsection{What the Results Establish}
Our results support one overarching interpretation: VulDelta works as a
sequence of eliminations of ambiguity---joint attribution eliminates identical
labels (Proposition~\ref{prop:collapse}), diff eliminates the identical
code bulk, behavior bridges the syntax--semantics gap, context removes the
guard-existence assumption, and symmetric retrieval prevents early directional
commitment.

Three findings follow. First, paired direction is fundamentally relational:
the joint-attribution gain is the dominant, statistically significant effect,
and all single-snippet baselines exhibit the collapse predicted by
Proposition~\ref{prop:collapse}. Second, the gain is driven by the
decision structure, not merely added knowledge: the full four-hypothesis
space, including the same-label hypotheses H2/H4, acts as structural guardrails
against forced directional guessing. Third, the layers are functionally
redundant yet mutually substitutable (RQ3), so an imperfect LLM-generated
graph degrades gracefully rather than failing catastrophically.

Since $97.0\%$ of the remaining errors are direction reversals rooted in
directional security semantics rather than retrieval coverage (RQ4), we argue
that future gains lie in predicate-level reasoning---explicitly testing
polarity, ownership, lifetime, and path coverage against each side---rather
than in expanding the knowledge graph.

\subsection{Implications for Security Practice}
\label{sec:implications}

Our results motivate modeling change direction and its conditions rather than
scoring versions separately in workflows such as patch review, dependency
upgrades, and configuration changes; these applications are not validated in
this paper and each would require dedicated evaluation. A tool that reports
``function X is vulnerable'' and ``function Y is patched'' independently asks
the analyst to perform the comparison; a tool that reports a role assignment
and the evidence for it makes the comparison the unit of review. The latter is
easier to audit because each decision is tied to a changed region, an
operation, and a condition.

Traceability is as important as accuracy. VulDelta's retrieved items carry
their hypothesis provenance and similarity scores, so an analyst can see why a
historical case was considered relevant and whether the analogy is sound. An
unexplained verdict is difficult to trust and to contest, especially when it
blocks a release or flags a patch.

The cost analysis provides a preliminary basis for deployment configurations.
Based on \textit{token consumption alone}, a lean configuration (e.g.,
retrieving only standardized templates) \textit{might be more suitable} for
bulk triage, where the goal is to rank pairs for human review; a full
configuration \textit{might be better suited} for audit settings that require
maximal evidence. These are theoretical trade-offs inferred from token
budgets; actual deployment decisions would require further empirical
measurement of end-to-end latency and throughput
(Section~\ref{sec:limitations}).

\subsection{Limitations and Threats to Validity}
\label{sec:limitations}

\textbf{External and construct validity.} Our evaluation covers only PrimeVul
and one backbone. PrimeVul is C/C++ and centered on memory-safety weaknesses;
behavior on other languages, on logic or configuration weaknesses, and on other LLM families is not established, particularly given the known sensitivity of LLMs to prompt formats and domain shifts~\cite{understand2025}. Every test pair contains one vulnerable
and one patched snippet, so the H2/H4 output channels are not empirically
validated in this paper and remain untested on same-label inputs; pair
accuracy also treats a reversal and a same-label error as equally wrong, which
RQ4 separates.

\textbf{Statistical validity and causal isolation.} The RQ2/RQ3 ablations use
87 pairs because LLM inference is expensive. The joint-attribution gain is
decisive, but the individual representation and knowledge increments are not
conventionally significant; their bootstrap intervals cross zero. Moreover,
each stage adds both a mechanism and additional input---C2 adds diff text, C3
adds behavior and context descriptions, and C4 injects retrieved
evidence---so prompt length and inference budget grow together with the
mechanism, and component-level increments cannot be attributed solely to the
mechanism. We report them as directional evidence, not proof; the
joint-attribution gain and the full-framework gain over joint-only attribution
are statistically significant and are not subject to this confound. A
matched-budget or random-evidence control would be needed to isolate
component-level effects, and we leave it to future work.

\textbf{Internal validity.} The knowledge graph is generated by an LLM, so
summaries can be incomplete or wrong. We mitigate this by excluding causes and
CVE descriptions from similarity scoring, using zero-temperature generation
with joint cause inputs, and measuring the retrieval-mismatch rate (3.1\%).
The manual error attribution is subjective; $\kappa=0.86$ indicates
substantial agreement, but a different taxonomy could shift the counts.
PrimeVul is public and the backbone's training data cannot be inspected, so
some test functions may have appeared in pretraining; all methods share this
risk, but absolute accuracy may be optimistic.

\textbf{Operational assumptions and latency.} The method assumes a localized,
single-file change. Moved checks, semantic-equivalent refactoring, multi-file
fixes, and configuration artifacts violate this assumption; the Supplementary
Material details each failure mode. Regarding deployment efficiency, our
evaluation focuses on token consumption and API call counts
(Section~\ref{sec:implementation}). We do not report end-to-end wall-clock
latency (e.g., p50/p95 times) or offline graph construction time, as these
metrics are highly dependent on specific API rate limits and hardware
conditions. While the disk cache mitigates repeated API calls, actual
deployment latency should be evaluated in the target environment.

\subsection{Ethics and Broader Impact}
\label{sec:ethics}

Vulnerability detection is dual-use. A tool that identifies vulnerabilities
can help defenders prioritize patches, but the same capability can help
attackers locate weaknesses. We release the method and evaluation artifacts
for defensive research; we do not release exploit-generation capabilities, and
the method produces a role verdict rather than a proof of exploitability.

A second concern is the use of a proprietary LLM API. Sending code to a
third-party service raises confidentiality issues for proprietary codebases; a
closed-source deployment would require an on-premise backbone or a contractual
data-handling agreement. The method itself is backbone-agnostic.

A third concern is over-reliance. A detector with 84.6\% pair accuracy is wrong on roughly one in seven pairs, and its errors are concentrated in the subtle directional cases that are hardest for humans~\cite{ullah2024llms}. Deploying it as an
oracle would create both false security and false alarm. The appropriate role
is triage: the tool narrows the set of pairs that need attention and supplies
evidence, while the reviewer remains responsible for the final judgment.

\section{Conclusion}
\label{sec:conclusion}

We presented VulDelta, a difference-centric framework treating the pair as the
unit of decision. VulDelta jointly attributes roles over four hypotheses,
represents the pair via diff-anchored code, bilateral behavior, and shared
context, and conditions inference on symmetrically retrieved evidence from a
two-layer knowledge graph. On PrimeVul, VulDelta achieves $84.60\%$ pair
accuracy ($+64.37$ points over the strongest baseline), reducing the
function--pair accuracy gap to near zero. Task formulation and pair
representation are first-order concerns: joint attribution supplies the
dominant gain, while representation and knowledge layers add moderate
increments with redundant evidence. Since $97.0\%$ of remaining errors are
direction reversals, the next step is to make directional security
semantics---polarity, ownership, lifetime, and path coverage---first-class in
the decision, and to validate H2/H4 on same-label testbeds, extend the diff
anchor beyond single files via program analysis, and build cost-aware
deployment configurations. We hope this encourages a broader shift from
scoring snippets to comparing them.


\balance
\bibliographystyle{IEEEtran}
\bibliography{references}
\end{document}


\title{Supplementary Material for \\ ``VulDelta: Difference-Centric Pairwise Vulnerability Detection via Joint Role Attribution''}
\maketitle

\section{Proofs}
\label{app:proofs}

\subsection{Proof of Proposition 1}
For a vulnerable--patched pair, exactly one side has label $1$ and the other label $0$. If a single-snippet detector assigns the same label $\ell$ to both sides, then one side receives $\ell=1$ while its true label is $0$, or one side receives $\ell=0$ while its true label is $1$; in either case at least one side is wrong, so the pair is incorrect. Pair accuracy therefore counts only pairs on which the detector assigns different labels to the two sides, which proves the bound.

\subsection{Proof of Proposition 2}
Swapping the inputs swaps \texttt{CodeX} with \texttt{CodeY} and $\beta_X$ with $\beta_Y$, while \texttt{ShareCode} and $\kappa$ are unchanged. Under hypothesis $\sigma(h)$, the mapping $(\beta_{\mathrm{vul}},\beta_{\mathrm{fix}})$ is the swap of the mapping under $h$. The template score in Eq.~\eqref{eq:template_score} is a symmetric function of the two behavior channels, and the instance score in Eq.~\eqref{eq:sumscore} is computed from the same context, so each candidate receives the same score under $(\sigma(h),\sigma(P))$ as under $(h,P)$. The top-$k$ sets are therefore swapped. An adjudicator that is invariant to the order of its evidence returns $\sigma(h)$ on $\sigma(P)$ whenever it returns $h$ on $P$, which is role equivariance.

\subsection{Proof of Proposition 3}
If $X=Y$, then \texttt{CodeX}=\texttt{CodeY} and \texttt{ShareCode}=X. The profile in Eq.~\eqref{eq:profile} is unchanged by $\sigma$, and the evidence sets for H1 and H3 coincide because the behavior channels are identical. A role-equivariant adjudicator assigns the same score to H1 and H3, so it cannot select one over the other; the only self-consistent directional output is a same-label hypothesis, H2 or H4.

\section{Reproduction Notes}
\label{app:repro}

All LLM-based conditions use the same backbone, the same prompt budget, temperature 0, and a fixed seed. The knowledge base is built from the training split only; the test split is used exclusively for online queries. The X/Y assignment is shuffled with a fixed seed so that position cannot be used as a cue. For each condition we log the prompt and completion tokens from the API response and report the average over the evaluated pairs. The retrieval index is fixed before any test query, and the ablation subset is selected once and reused across all RQ2/RQ3 configurations.

Swapping $X$ and $Y$ for every test pair and re-running the full VulDelta
pipeline leaves aggregate Pair-Acc stable (85.06\% vs.\ 84.60\%). Instance-
level equivariance is asymmetric: 98.87\% of original H3 predictions correctly
flip to H1, whereas only 67.97\% of original H1 predictions flip to H3. This
asymmetry is consistent with the LLM's positional bias: when the vulnerable
snippet is swapped to the first position the model flips easily
(H3$\rightarrow$H1), but its positional prior resists the flip
(H1$\rightarrow$H3) when it moves to the second position. In the original
order, some true H3 pairs are falsely predicted as H1; after swapping, these
false positives become true positives because the X-preference aligns with
the new ground truth---which is why aggregate accuracy remains stable despite
imperfect instance-level equivariance.

\section{Prompt Templates and Output Parsing}
\label{app:prompts}

We release the complete implementation, including data construction scripts,
the knowledge-graph building pipeline, and all unabridged prompt templates, in
our anonymous repository: \url{https://anonymous.4open.science/r/mjyproject-8928}.

\subsection{Retrieval Budgets and Evidence Aggregation}
The retrieval process uses three distinct budgets: (1) \(k_t=3\) controls how
many standardized templates are selected from the L1 layer; (2) \(k=5\)
selects the global top-5 unique historical instances from the L2 layer after
merging all four hypotheses; and (3) at most the top-3 instances are rendered
in full detail in the final LLM prompt, while the remaining are listed by ID
only. Candidates from the four hypotheses are merged by retaining, for each
historical instance, only the occurrence with the highest \texttt{SumScore}
and its hypothesis provenance; the pool is sorted in descending
\texttt{SumScore} order, with ties broken by chronological order in the
knowledge graph for deterministic execution.

\subsection{Inference Prompt Template}
Fig.~\ref{fig:prompt} shows the core inference prompt; the dynamic blocks
\texttt{\{std\_templates\_nl\}} and \texttt{\{instance\_nl\}} are rendered
from the retrieved L1 templates and L2 instances, respectively.
\begin{figure}[t]
\hrule
\vspace{6pt}
\begin{small}
\begin{verbatim}
Role: senior vulnerability analyst. Label each
side of (X, Y) as vul or fix.
Input: [P1] code {xCode, yCode, xBehavior, 
yBehavior, Context}
       [P2] templates {std_templates_nl}
       [P3] cases {instance_nl}

Procedure:
 (0) list X's and Y's key operations separately
(no swapping);
 (1) score H1(vul,fix) H2(vul,vul) H3(fix,vul) 
H4(fix,fix), 0-100 each, using only the cases
retrieved for that hypothesis;
 (2) output x_label, y_label, root cause, fix 
effect, decisive lines.

Output: {"x_key_operations", "y_key_operations",
"x_label", "y_label","vul_root_cause", 
"fix_effect_desc", "think_path"}
\end{verbatim}
\end{small} 
\vspace{6pt}
\hrule
\caption{The inference prompt template for VulDelta. The dynamic knowledge blocks (\texttt{\{std\_templates\_nl\}} and \texttt{\{instance\_nl\}}) are rendered based on the retrieved evidence.}
\label{fig:prompt}
\end{figure}

\subsection{Output Parsing and Error Handling}
Our system enforces robustness through a two-level retry and parsing mechanism:
\begin{itemize}
    \item \textbf{Network-level Retry.} The LLM API calls are wrapped with an exponential backoff retry mechanism to handle rate limits and transient network failures. The prompt remains identical across these retries.
    \item \textbf{JSON Extraction and Validation.} Since LLMs may wrap the JSON in markdown blocks or add conversational text, the parser locates the first opening brace \texttt{\{} and the last closing brace \texttt{\}} to extract the JSON substring. It then applies \texttt{json.loads} to parse the predicted labels (\texttt{x\_label}, \texttt{y\_label}) and the reasoning trace.
    \item \textbf{Fallback Strategy.} If the JSON is malformed or parsing fails, the system captures the exception, logs the raw unparsed response for offline auditing, and returns a \texttt{None} prediction. During evaluation, any \texttt{None} prediction is strictly counted as an incorrect pair classification, ensuring our reported accuracy is conservative and not artificially inflated by failed parses.
\end{itemize}

\section{Experimental Configurations}
\label{app:configs}

\textbf{RQ2 stages.} \textbf{C0} judges X and Y independently and combines the two verdicts (two model calls per pair). \textbf{C1} places both full codes in a single prompt and attributes both roles in one pass, without profile or knowledge. \textbf{C2} adds line-level diff localization to C1. \textbf{C3} further adds bilateral behavior descriptions and shared context. \textbf{C4} adds symmetric retrieval restricted to H1/H3; \textbf{C5} is the full framework (adds H2/H4) and is identical to the RQ3 baseline.

\textbf{RQ3 removals.} Knowledge types that act as retrieval signals are removed on both sides: standardized templates disable the template retrieval layer ($s_1{=}0$, instance-layer direct recall) and filter \texttt{StdVulBehavior}/\texttt{StdFixBehavior} and \texttt{CWEID} entities before injection; behavior disables the behavior signal ($s_2{=}0$) and masks instance behavior-pattern descriptions; context disables the context signal ($s_3{=}0$) and excludes \texttt{CONTEXT} entities from the graph. Payload entity types that play no role in similarity scoring are filtered or masked from the retrieved subgraph onward: causes (\texttt{VULCAUSE}/\texttt{FIXCAUSE}), CWE identifiers and CVE descriptions (template content retained), difference states (\texttt{DIFFSTATE} change-fragment descriptions), and historical code contents (\texttt{VULCODE}/\texttt{FIXCODE}; the X/Y codes under test are unaffected).

\textbf{RQ4 categories.} All erroneous complete-test-set pairs are categorized as P-R (direction reversal), P-B (both safe), or P-V (both vulnerable). For the P-R cases, two annotators inspect the inference traces, injected templates, and retrieved instances, and assign each error to the first stage that determined the reversal: E1 (surface repair/guard-pattern matching), E2 (security-condition/ownership/type direction reversal), E3 (diff-anchor/context incompleteness), or E4 (retrieval-evidence mismatch).

\textbf{Cost protocol.} We use the token counts logged for each configuration to compute the cost of each component. The analysis is descriptive: it identifies which evidence types are cheap to remove and which removals are expensive in accuracy, but it does not assume that per-type savings combine linearly.

\section{Full Ablation Tables}
\label{app:full_tables}

Tables~\ref{tab:rq2_full} and~\ref{tab:rq3_full} report the complete RQ2 and
RQ3 results summarized in Sections V.G and V.H. In the
P/R/F1 column, a single value indicates that precision, recall, and F1
coincide (as in the full framework, where both sides' predictions are
consistent).

\begin{table*}[t]
\caption{RQ2 stage-wise ablation (87-pair subset). $\Delta$Pair-Acc and
McNemar $p$ are computed against C5; $p_{\mathrm{cc}}$ is the
continuity-corrected value.}
\label{tab:rq2_full}
\centering\footnotesize
\setlength{\tabcolsep}{5pt}
\begin{tabularx}{\textwidth}{@{}>{\raggedright\arraybackslash}p{.115\textwidth}
>{\centering\arraybackslash}p{.07\textwidth}
>{\centering\arraybackslash}p{.115\textwidth}
>{\centering\arraybackslash}p{.07\textwidth}
>{\centering\arraybackslash}X
>{\centering\arraybackslash}p{.07\textwidth}
>{\centering\arraybackslash}p{.075\textwidth}
>{\centering\arraybackslash}X@{}}
\toprule
\textbf{Config} & \textbf{Pair-Acc} & \textbf{Wilson 95\% CI} & \textbf{Acc} &
\textbf{P/R/F1} & \textbf{Tokens} & \textbf{$\Delta$ (pp)} & \textbf{$p$ ($p_{\mathrm{cc}}$)} \\
\midrule
C0 Independent & 16.09 & [9.83, 25.22] & 55.17 & 60.98/28.74/39.06 & 874 & $-$65.52 & $<$0.001 ($<$0.001) \\
C1 Joint & 67.82 & [57.43, 76.70] & 70.11 & 70.11 & 1391 & $-$13.79 & 0.0047 (0.0095) \\
C2 +Diff & 72.41 & [62.23, 80.71] & 74.14 & 74.29 & 1511 & $-$9.20 & 0.0325 (0.0614) \\
C3 +Profile & 77.01 & [67.14, 84.60] & 78.74 & 79.07/78.16/78.61 & 3152 & $-$4.60 & 0.2059 (0.3428) \\
C4 +H1/H3 & 79.31 & [69.65, 86.49] & 79.89 & 79.55/80.46/80.00 & 6300 & $-$2.30 & 0.480 \\
C5 Full (+H2/H4) & \textbf{81.61} & [72.19, 88.35] & \textbf{81.61} & \textbf{81.61} & 9347 & --- & --- \\
\bottomrule
\end{tabularx}
\end{table*}

\begin{table*}[t]
\caption{RQ3 knowledge-type ablation (87-pair subset). $p$: McNemar test
against the baseline. Tokens are total tokens per pair; prompt tokens in
parentheses.}
\label{tab:rq3_full}
\centering\footnotesize
\setlength{\tabcolsep}{5pt}
\begin{tabularx}{\textwidth}{@{}>{\raggedright\arraybackslash}p{.13\textwidth}
>{\centering\arraybackslash}p{.07\textwidth}
>{\centering\arraybackslash}p{.115\textwidth}
>{\centering\arraybackslash}p{.07\textwidth}
>{\centering\arraybackslash}X
>{\centering\arraybackslash}p{.09\textwidth}
>{\centering\arraybackslash}p{.075\textwidth}
>{\centering\arraybackslash}X@{}}
\toprule
\textbf{Config} & \textbf{Pair-Acc} & \textbf{Wilson 95\% CI} & \textbf{Acc} &
\textbf{P/R/F1} & \textbf{Tokens} & \textbf{$\Delta$ (pp)} & \textbf{$p$} \\
\midrule
--- (full)  & \textbf{81.61} & [72.19, 88.35] & \textbf{81.61} & \textbf{81.61} & 9347 (8261) & --- & --- \\
stdBehavior & 79.31 & [69.65, 86.49] & 79.31 & 79.31 & 7451 (6320) & $-$2.30 & 0.480 \\
behavior & 79.31 & [69.65, 86.49] & 79.31 & 79.31 & 7833 (6750) & $-$2.30 & 0.564 \\
CWE/CVE & 79.31 & [69.65, 86.49] & 79.89 & 80.23/79.31/79.77 & 8447 (7384) & $-$2.30 & 0.527 \\
cause & 78.16 & [68.39, 85.55] & 78.74 & 79.07/78.16/78.61 & 8259 (7270) & $-$3.45 & 0.405 \\
diffstate & 78.16 & [68.39, 85.55] & 79.89 & 78.89/81.61/80.23 & 8606 (7501) & $-$3.45 & 0.317 \\
context & 77.01 & [67.14, 84.60] & 77.59 & 77.91/77.01/77.46 & 8246 (7179) & $-$4.60 & 0.157 \\
code & 77.01 & [67.14, 84.60] & 77.01 & 77.01 & 8175 (7077) & $-$4.60 & 0.206 \\
\bottomrule
\end{tabularx}
\end{table*}

\section{Applicability Boundaries}
\label{app:boundaries}

VulDelta assumes localized, single-file changes; other scenarios introduce
the following boundaries.

\textbf{Moved checks and incomplete context.} If a patch moves the security
check into a macro or a caller, \texttt{ShareCode} may miss the condition
that makes the change safe; RQ4 attributes 4 reversal cases (E3) to this
cause.

\textbf{Semantic-equivalent refactoring.} Extensive semantics-preserving
refactoring makes line-level diff noisy; AST-level diffing or control-flow
normalization would be needed to align functional semantics.

\textbf{Multi-file and cross-function fixes.} Localized diff misses fixes
applied in a distant caller or header file; call graphs and data-flow
analysis would be needed to bundle such changes into unified pairs.

\textbf{Configuration and non-code artifacts.} Insecure configurations
(YAML, JSON) require domain-specific parsers rather than line-level code
diff.

\textbf{Input requirements.} Snippets must be parsable, represent the same
logical function, and be diffed on normalized code; failing pairs should be
routed to a fallback (e.g., full-function semantic matching).

\textbf{Graph noise.} LLM-generated summaries can be imperfect, but the low
retrieval-mismatch rate (3.1\% of reversals) shows that multi-dimensional
scoring tolerates noisy nodes without letting a wrong one dominate.

\section{Knowledge Graph Construction}
\label{app:graph}

The L2 instance layer stores nine descriptive entity types generated by the LLM: \texttt{VulBehavior}, \texttt{FixBehavior}, \texttt{Context}, \texttt{VulCause}, \texttt{FixCause}, \texttt{DiffState}, \texttt{CVEDesc}, \texttt{VulCode}, and \texttt{FixCode}. Unlike databases that extract exact identifiers, these entities are structured natural-language summaries grounded in code diffs. Behaviors and contexts are retrieval keys; causes, difference states, and CVE descriptions provide attribution evidence; code entities anchor sources. Relations such as \texttt{fixes\_vulnerable\_behavior}, \texttt{patches}, \texttt{triggers}, \texttt{resolves}, and \texttt{manifests\_in} connect them. The L1 template layer contains \texttt{StdVulBehavior}, \texttt{StdFixBehavior}, and \texttt{CWEID}; \texttt{BelongCWE} and \texttt{CorrespondFix} express category membership and behavior pairing, and \texttt{ClusterFrom} links templates to source instances. Entities and relations are serialized as quadruples for incremental updates.

Each historical sample provides vulnerable/patched code, a CWE ID, and a CVE description. The profiling procedure transforms it into a subgraph: diff locates \texttt{VulCode}/\texttt{FixCode} and supports \texttt{DiffState}; security-critical code yields \texttt{VulBehavior}/\texttt{FixBehavior}; shared code and diff yield \texttt{Context}; code plus the CVE description yields \texttt{VulCause}/\texttt{FixCause}. Causes are injected after retrieval rather than used in similarity scoring. Generation uses a strict zero-temperature prompt, and causes are generated with the CVE description and \texttt{DiffState} as joint inputs to prevent semantic drift. Causes and CVE descriptions are not similarity keys, so a minor hallucination in these summaries cannot disrupt ranking; their influence is confined to adjudication, where the model can weigh them against the current code.

Templates are induced independently within each CWE group. Ordered clustering considers code phase, protection pattern, and repair operation; samples join a cluster only when both vulnerability and repair patterns are sufficiently similar. The first 10 pairs initialize clusters, and remaining samples are compared streaming with dynamic summaries containing sample count, general vulnerability logic, and repair logic. A cluster bound, strict/relaxed prompting, redundancy checks, merge suggestions, and periodic re-induction control stability. Clustering uses temperature 0 and a fixed seed. Each cluster yields \texttt{StdVulBehavior}/\texttt{StdFixBehavior} linked by \texttt{CorrespondFix}, \texttt{BelongCWE}, and \texttt{ClusterFrom}, providing a global index with provenance. CWE isolation reflects a security-specific inductive bias: a null-dereference fix and a buffer-bound fix may share superficial patterns but answer different security questions.

\section{Case Study}
\label{app:case}

\begin{figure}[t]
\centering
\includegraphics[width=.85\textwidth]{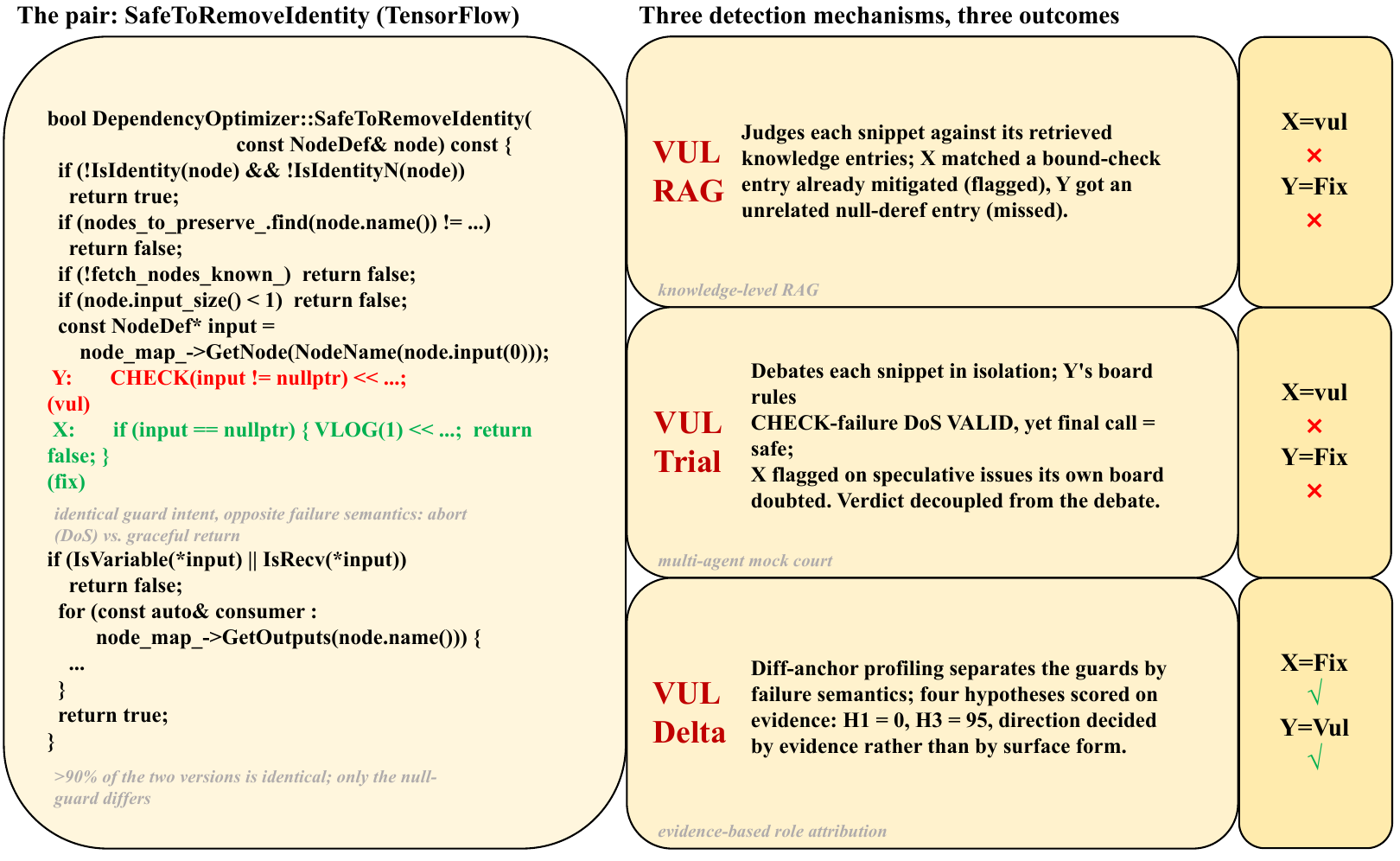}
\caption{Decision processes of three methods on the same code pair. Vul-RAG and VulTrial reason about each snippet in isolation and reverse the direction; VulDelta anchors the failed-lookup difference, contrasts the two failure modes, and selects H3 (X patched, Y vulnerable).}
\label{fig:case}
\end{figure}

Fig.~\ref{fig:case} shows TensorFlow's \texttt{DependencyOptimizer\allowbreak::SafeToRemoveIdentity} from PrimeVul. The versions differ only in failed table-lookup handling: the patched side logs and returns false on null input, whereas the vulnerable side invokes \texttt{CHECK(input != nullptr)}, terminating the process. Both superficially resemble null-pointer guards; their failure semantics determine direction. More than 90\% of the two versions are identical, so only the null-guard differs.

Vul-RAG retrieves a missing-bounds check item for the patched side, which the existing \texttt{input\_size() < 1} check superficially corroborates, leading to a vulnerable prediction. For the other side, renegotiation-null-pointer knowledge misses \texttt{CHECK}'s termination semantics. VulDelta instead anchors the failed-lookup difference, contrasts ``log and return false'' with ``terminate on \texttt{CHECK} failure,'' and adds the identity-node input-validity context. Evidence supports H3 rather than H1. VulTrial's researcher mentions \texttt{CHECK} termination, but the argument does not reliably reach its final verdict. The case illustrates the difference between having the right fact and using it in the right comparison: VulDelta's advantage is not that it knows more about \texttt{CHECK}, but that the pair profile makes the contrast between the two failure modes the object of the decision.